\documentclass{aa}  

\usepackage{graphicx}
\usepackage{txfonts}
\usepackage{rotating}
\begin{document} 
\title{The Asymmetric Nuclear AGN Outflows in the Hyper-Luminous Obscured Quasar WISE J224607.6--052634.9}

\author{Mai Liao \inst{1,2,3}
          \and Roberto J. Assef\inst{1} \and Chao-Wei Tsai\inst{2,4,5} \and Manuel Aravena\inst{1} \and Rom\'an Fern\'andez Aranda\inst{6} \and Andrew W. Blain\inst{7} \and Tanio D\'iaz-Santos\inst{8} \and Peter Eisenhardt\inst{9} \and J. Gonz\'alez-L\'opez\inst{10,11} \and Hyunsung D. Jun\inst{12,13} \and Xiaofeng Li\inst{14} \and Guodong Li\inst{15} \and Lee R. Martin\inst{7} \and Ana Posses\inst{16} \and Devika Shobhana\inst{1} \and Manuel Solimano\inst{6} \and Daniel Stern\inst{9} \and Andrey Vayner\inst{17,18} \and Jingwen Wu\inst{2,5} \and Dejene Zewdie\inst{19}
          }

\institute{
Instituto de Estudios Astrof\'isicos, Facultad de Ingenier\'ia y Ciencias, Universidad Diego Portales, Av. Ej\'ercito Libertador 441, Santiago, Chile
\and
National Astronomical Observatories, Chinese Academy of Sciences, 20A Datun Road, Chaoyang District, Beijing 100101, China
\and
Chinese Academy of Sciences South America Center for Astronomy, National Astronomical Observatories, CAS, Beijing, 100101, China\\
\email{mai.liao@mail.udp.cl}
\and 
Institute for Frontiers in Astronomy and Astrophysics, Beijing Normal University, Beijing 102206, China
\and 
School of Astronomy and Space Science, University of Chinese Academy of Sciences, Beijing 100049, China
\and 
Centro de Astrobiolog\'ia (CAB), INTA-CSIC, Carretera de Ajalvir km 4, Torrej\'on de Ardoz 28850, Madrid, Spain
\and 
Physics $\&$ Astronomy, University of Leicester, 1 University Road, Leicester LE1 7RH, UK
\and 
Institute of Astrophysics, Foundation for Research and Technology - Hellas (FORTH), Voutes, 70013 Heraklion, Greece
\and 
Jet Propulsion Laboratory, California Institute of Technology, 4800 Oak Grove Drive, Pasadena, CA 91109, USA
\and 
Instituto de Astrof\'isica, Facultad de F\'isica, Pontificia Universidad Cat\'olica de Chile, Santiago 7820436, Chile
\and 
Las Campanas Observatory, Carnegie Institution of Washington, Ra\'ul Bitr\'an 1200, La Serena, Chile
\and 
Department of Physics, Northwestern College, 101 7th St SW, Orange City, IA 51041, USA
\and
School of Physics, Korea Institute for Advanced Study, 85 Hoegiro, Dongdaemun-gu, Seoul 02455, Republic of Korea
\and 
School of Computer Science and Information Engineering, Changzhou Institute of Technology, Changzhou 213002, China
\and 
Kavli Institute for Astronomy and Astrophysics, Peking University, Beijing, 100871, China
\and
Department of Physics and Astronomy and George P. and Cynthia Woods Mitchell Institute for Fundamental Physics and Astronomy, Texas A$\&$M University, 4242 TAMU, College Station, TX 77843-4242, USA
\and
PAC, California Institute of Technology, 1200 E. California Boulevard, Pasadena, 91125, CA, USA
\and
Florida Gulf Coast University, 10501 FGCU Blvd. South, Fort Myers, 33965, FL, USA
\and
Centre for Space Research, North-West University, Potchefstroom 2520, South Africa
             }


 
  \abstract
   {WISE J224607.6$-$052634.9 (W2246$-$0526) is one of the most luminous obscured quasars known and therefore an ideal laboratory for probing active galactic nucleus (AGN) feedback.}
   {In this work, we aim to characterize the nuclear gas dynamics traced by [C{~\sc ii}] 157.7$\rm \mu $m emission, with emphasis on the spatial extent, energetics, and potential impact of the nuclear outflows.}
   {We use recently reported ALMA high-resolution [C{~\sc ii}] observations ($\simeq 0.07^{\prime\prime}$ (460 pc) beam), and previously reported ALMA moderate-resolution [C{~\sc ii}] observations ($\simeq~$0.35$^{\prime\prime}$ (2.3 kpc) beam), as well as new ALMA deep but low-resolution [C{~\sc ii}] ALMA observations ($\simeq~$0.4$^{\prime\prime}$ (2.6 kpc) beam).}
{We find spatially resolved nulcear asymmetric [C{~\sc ii}] outflows are observed within a radius of 1.5~kpc. Although their velocities are relatively low ($400\lesssim v_{\mathrm{out}}\lesssim800~\mathrm{km\,s^{-1}}$),
they are among the most powerful outflows traced by [C {\sc ii}] known given their compact extent. Comparison with moderate-resolution observations shows that the galaxy-scale velocity gradient reported in a previous study is most likely due to these outflows and not rotation. The nuclear blue-shifted outflows are found along the direction towards the northwestern merging companion galaxy C1, which is located at a projected distance of 7.5 kpc from the center of W2246--0526. A combination of high-resolution and deep, low-resolution observations shows the blue-shifted gas extends as far as the companion galaxy C1 whereas the red-shifted gas remain trapped near the nucleus. However we cannot clearly separate the dynamical contribution of the merger from these extended blue outflows at present.
We speculate that the tidal interaction between the quasar host and its northwestern merging companion galaxy may be responsible for lowering the ISM density in the northwest direction and allowing the blue-shifted nuclear outflows to reach larger scales than red-shifted nuclear outflows.}
   {}


   \maketitle
%

\section{Introduction}
The evolution of massive galaxies appears to be closely related to the growth of their central supermassive back holes (SMBHs). 
Observational evidence includes the tight correlations between the SMBH mass and the stellar velocity dispersion and the stellar mass of the galaxy's spheroidal component \citep[e.g.,][]{2013ARA&A..51..511K}, as well as the synchronization of the cosmic black hole growth history and the star formation history of the universe \citep[e.g.,][]{2014ARA&A..52..589H}.
Simulations find that feedback from active galactic nuclei (AGN) is fundamental to explain these correlations as well as the observed galaxy mass and luminosity functions \citep[e.g.,][]{2005Natur.433..604D,2006MNRAS.365...11C,2008ApJS..175..356H}.
AGN-driven outflows are prevalent and widespread, including sub-relativistic outflows at sub-pc scale revealed by X-ray and ultraviolet spectroscopy \citep[e.g.,][]{2013MNRAS.430.1102T}, as well as ionized (usually traced by [O{~\sc iii}]), neutral atomic (e.g., traced by [C{~\sc ii}]) and molecular (e.g., traced by CO) outflows at (sub-) kpc galactic scales with velocities from a few thousands to a few hundreds $\rm km~s^{-1}$ \citep[e.g.,][]{2013MNRAS.433..622M,2014MNRAS.442..784Z,2016ApJ...816L...6D,2019A&A...630A..59B,2022A&A...658A.155R,2023MNRAS.519.5246S}.

Hot dust-obscured galaxies \citep[Hot DOGs,][]{2012ApJ...756...96W,2012ApJ...755..173E} are a rare population of hyper-luminous, obscured quasars
identified by the Wide-field Infrared Survey Explorer \citep[WISE,][]{2010AJ....140.1868W}. 
Their bolometric luminosities exceed $10^{13}$ $\rm L{\odot}$, and 10\% exceed $10^{14}$ $\rm L{\odot}$, with no indication of gravitational lensing \citep{{2015ApJ...805...90T}}. Their obscurations are in the range of 2.5 $\lesssim$ E(B-V)$\lesssim$ 25 mag \citep{2015ApJ...804...27A} in the optical and can be close to, or above, the Compton-thick limit in the X-rays \citep{2014ApJ...794..102S,2015ApJ...804...27A,2015A&A...574L...9P,2020ApJ...897..112A,2024ApJ...971...40L,2026A&A...705A..90V}.
Hot DOGs are likely radiating at or above the Eddington limit \citep[e.g.,][]{2018ApJ...852...96W,2018ApJ...868...15T,2024ApJ...971...40L}, and potentially probe a key stage in the evolution of massive galaxies in which the AGN feedback is radiatively clearing out its surrounding medium and potentially shutting down star-formation \citep[e.g.,][]{2018Sci...362.1034D,2020ApJ...888..110J,2020ApJ...905...16F,2022ApJ...934..101A}.

WISE J224607.6--052634.9 (W2246--0526) is the most luminous and distant Hot DOG known, with $L_{\rm bol} = $ 3.6 $\times~10^{14}$ $\rm L{\odot}$ at $z = $ 4.6 \citep{2016ApJ...816L...6D, 2018ApJ...868...15T}, and is also one of the most luminous obscured quasars reported to date \citep{2015ApJ...805...90T}. \cite{doi:10.1126/sciadv.aek9035} (hereafter, Paper I) recently  reported a dynamical measurement of its SMBH mass of $M_{\mathrm{BH}} = 6.5^{+0.6}_{-0.7}~\times~10^{9}\,\mathrm{M}_{\odot}$ with high-resolution [C{~\sc ii}] 157.7$\mu$m and CO (12-11) 216.93$\mu$m observations. This measurement is consistent with the estimate of $M_{\mathrm{BH}}$ = 4.0$^{+6.0}_{-2.4}$ $\times~10^{9}~\rm M_{\sun}$ presented earlier by \cite{2018ApJ...868...15T} using the broad Mg II 2800\AA~emission line. The $M_{\mathrm{BH}}$ measured by Paper I implies a super-Eddington accretion rate of $\lambda_{\rm Edd}$ = $1.54^{+0.19}_{-0.13}$. \cite{2016ApJ...816L...6D} 
obtained observations of the [C{~\sc ii}] 157.7$\mu$m emission line in W2246--0526 with ALMA at a spatial resolution of 0.35$\arcsec$ (2.3 kpc), and found a rather uniform, broad velocity dispersion (FWHM $\sim$ 400--600 $\rm km~s^{-1}$) throughout the host galaxy, which they interpreted as a highly turbulent ISM, possibly due to an
isotropical outflowings from the inner regions of the galaxy. 
In their dynamical analysis, however, Paper I showed that, at least in the nuclear regions, there is a significant contribution from outflowing gas that affects the direct interpretations of the moment 2 maps of this emission line, such as those relied on by \cite{2016ApJ...816L...6D}.

Here we study these nuclear outflows in W2246-0526 using the higher spatial-resolution [C{~\sc ii}] observations presented in Paper I. These have a beam of 0.13$\arcsec \times$ 0.09$\arcsec$ (0.089$\arcsec \times$ 0.053$\arcsec$) in the natural- (uniform-) weighted data-cube, which represents an improvement in spatial resolution by a factor of $\simeq 3-5$ compared to \cite{2016ApJ...816L...6D}. 
We focus on characterizing the properties of the nuclear outflows such as their spatial extension and energetics, and discuss potential effects based on the measured properties.

This paper is structured as follows.
Section 2 discusses the observations and data reduction. Section 3 presents the detailed spectral analysis we use to isolate the spatial outflows from the dispersion-dominated kinematics. Section 4 discusses the nuclear outflow properties. We summarize our results in Section 5. Throughout the paper, we adopt a flat $\Lambda$CDM cosmology with $H_0 = 70\, \mathrm{km\,s^{-1}\, Mpc^{-1}}$ and $\Omega_\mathrm{m} = 0.3$. At $z$ = 4.6, this cosmology implies an angular scale of 6.5 kpc/$\arcsec$.

\section{Observations and data reduction} \label{data_reduction}
The observations of the [C{~\sc ii}] emission line in W2246--0526 used in this study were recently presented in Paper I. Here we summarize their main aspects, and refer the reader to Paper I for further details. The observations were obtained during the ALMA Cycle-4 (ID: 2016.1.00184.S) on UT 2017 July 28 using 45 antennas. 
The data were collected using the band 7 receiver in two observing sessions with a total on-source integration time of 80 min (each with a 40 min duration).
The [C{~\sc ii}] line was placed close to the center of the reference spectral window, while the other three spectral windows were used to detect the underlying continuum emission bluewards of the line.

The data were reduced using the Common Astronomy Software Applications ({\tt{CASA}}) package \citep[version 4.7.2,][]{2007ASPC..376..127M}. The continuum was subtracted from the calibrated visibilities using the task $\tt uvcontsub$ with a zeroth-order polynomial fitted to the continuum spectral window (SPW) immediately next to the one containing the emission line. We created two cubes for the [C{~\sc ii}] line emission, one using natural weighting and the other using uniform weighting (hereafter, these two data cubes are referred to as HN and HU, respectively; see Table~\ref{data cube}). Both are useful as the former's higher signal-to-noise ratio (SNR) allows us to better study the outer regions, and the latter's higher spatial resolution allows us to better study the kinematics closer to the SMBH. Both cubes were created using the task {\tt{tclean}} with a pixel size of 0.01$\arcsec$ (i.e., at least 5 cells per synthesized beam, see below) and a channel velocity width of 30 $\rm km~s^{-1}$. The cubes were cleaned down to a level of 2$\sigma$, where $\sigma$ is the average rms per channel of the [C{~\sc ii}] spectral window, calculated using a source-free rectangular region in the dirty images. The synthesized beams of the two data cubes have FWHM of 0.13$\arcsec$ $\times$ 0.09$\arcsec$ (position angle PA = -66$^{\circ}$), and 0.089$\arcsec$ $\times$ 0.053$\arcsec$ (PA = -81.7$^{\circ}$) for the natural and uniform weightings schemes, respectively. The average noise of the data cubes are 0.20 and 0.44 mJy $\rm beam^{-1}$ per channel, respectively.

Using the same reduction procedure, we also constructed a natural-weighting data cube from the moderate-resolution [C~{\sc ii}] observations (project code: 2013.1.00576.S), previously presented by \cite{2016ApJ...816L...6D}. Hereafter, this data cube is referred to as MN (see Table~\ref{data cube}). The MN data cube has a synthesized beam FWHM of $0.385^{\prime\prime}\times0.355^{\prime\prime}$ and an average noise of 0.55 mJy $\rm beam^{-1}$ per channel.
This cube serves as a reference for Section~\ref{comparison_moderate}, where we test whether the galaxy-scale velocity gradient is produced by rotation as reported in \cite{2016ApJ...816L...6D} or by nuclear outflows.

We further created a combined, natural-weighting data cube by merging the high-resolution and deep, low-resolution [C~{\sc ii}] observations (project code: 2018.1.00333.S). Hereafter, this data cube is referred to as HLN (see Table~\ref{data cube}).
The average noise of the HLN is 0.09 mJy $\rm beam^{-1}$ per channel.
This cube has a synthesized beam FWHM of $0.356^{\prime\prime}\times0.286^{\prime\prime}$ and overcomes the maximum recoverable scale (MRS) limitation of the high-resolution data, enabling us to study the [C~{\sc ii}] kinematics and outflow properties on galaxy scales in Section~\ref{combine_deep_cii}.

\begin{figure*}[htbp!]
\centering
\includegraphics[width=1\columnwidth]{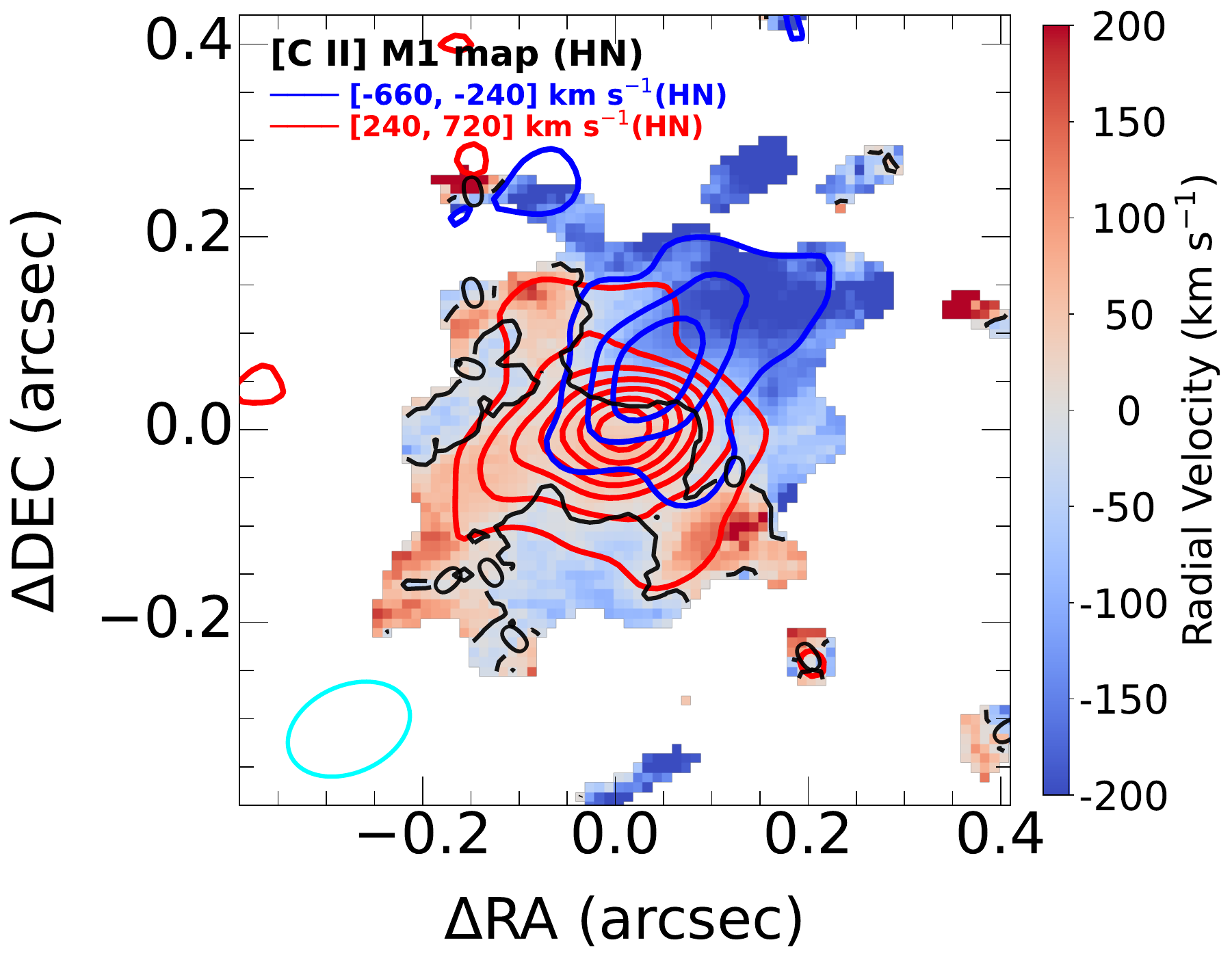}
\includegraphics[width=1\columnwidth]{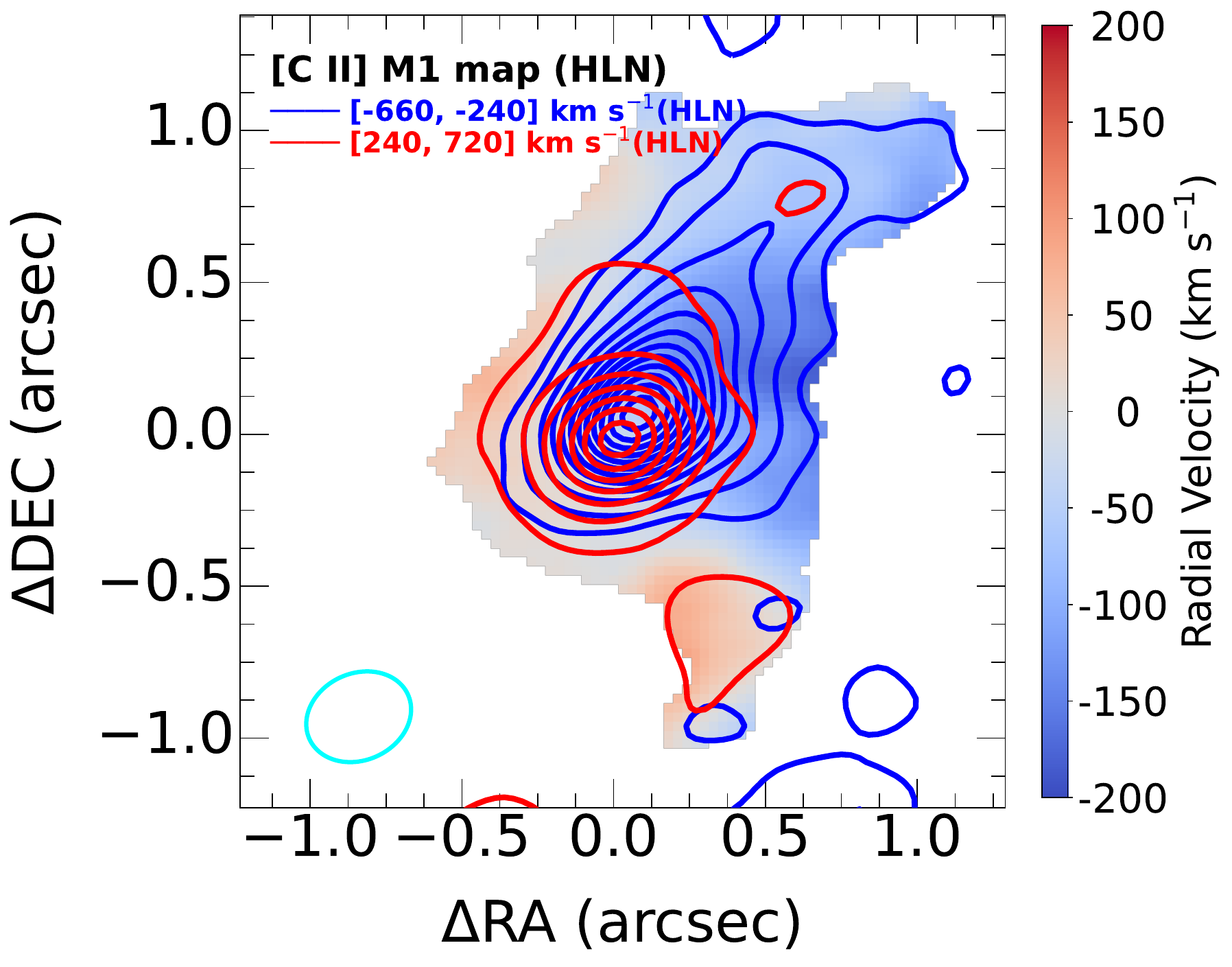}

	\caption{Asymmetric blue-shifted gas and red-shifted gas, traced by collapsing [C~{\sc ii}] emission in the high-velocity channels (blue: [$-660$, $-420$]~$\rm km~s^{-1}$; red: [$240$, $720$]~$\rm km~s^{-1}$), are overlaid on the first-moment maps. The left panel is for the high-resolution data alone (beam FWHM: $0.13^{\prime\prime} \times 0.09^{\prime\prime}$, PA = $138^{\circ}$; presented in Paper~I and reproduced here for completeness), while the right panel is for the high+deep, low-resolution data (beam FWHM: $0.356^{\prime\prime} \times 0.286^{\prime\prime}$, PA = $-66^{\circ}$). See Table~\ref{data cube} for details. The synthesized beams are indicated by cyan ellipses in the lower-left corners.
    Contours are shown at \(\ge 3\sigma\) relative to the respective velocity-channel collapsed M0 maps.}
\label{M1_outflows}
\end{figure*} 
  
\begin{table*}
    \caption[]{ALMA [C\,{\sc ii}] observations and data cubes used in this work.}
    \label{data cube}
   $$
    \begin{array}{llll}
        \hline
        \noalign{\smallskip}
        $Observation$ & $Cube$ & $Short Name$ & $Clean beam FWHM$ \\
        \noalign{\smallskip}
        \hline
        \noalign{\smallskip}
        $High-resolution$ & $Uniform-weighting$ & $HU$ & 0.089^{\prime\prime} \times ~0.053^{\prime\prime} \\
        $High-resolution$ & $Natural-weighting$ & $HN$ & 0.130^{\prime\prime}  \times ~0.090^{\prime\prime} \\
        \noalign{\smallskip}
        $Moderate-resolution$ & $Natural-weighting$ & $MN$ & 0.385^{\prime\prime}  \times ~0.355^{\prime\prime} \\
        \noalign{\smallskip}
        $High-resolution + deep, low-resolution$ & $Natural-weighting$ & $HLN$ & 0.356^{\prime\prime} \times ~0.286^{\prime\prime} \\
        \noalign{\smallskip}
        \hline
    \end{array}
    $$
\end{table*}

\section{Spectro-Spatial Modeling} \label{spectra_fitting}
Using the first and second moments (M1 and M2) of the HU and HN, Paper I found that the [C~{\sc ii}] kinematics in W2246--0526 are dispersion dominated, with M1 velocities of $-200$ to $100~\mathrm{km~s^{-1}}$ and a high velocity dispersion of $\sigma \approx 170$--$250~\mathrm{km~s^{-1}}$ (FWHM $\simeq 400$--$600~\mathrm{km~s^{-1}}$). Channel maps from Paper I further reveal clear blue- and red-shifted outflow signatures in the HN. As shown in the left panel of Figure~\ref{M1_outflows} (see also Figure~S11 of Paper I), the fast-moving gas associated with these outflows accounts for most of the spatial structure seen in M1, indicating that M1 is dominated by outflows rather than rotation.
Because these outflow signatures are difficult to disentangle base solely on the moment maps, Paper I relied on detailed kinematic modeling.

\begin{figure*}[tb]
\centering
\includegraphics[width=1.5\columnwidth]{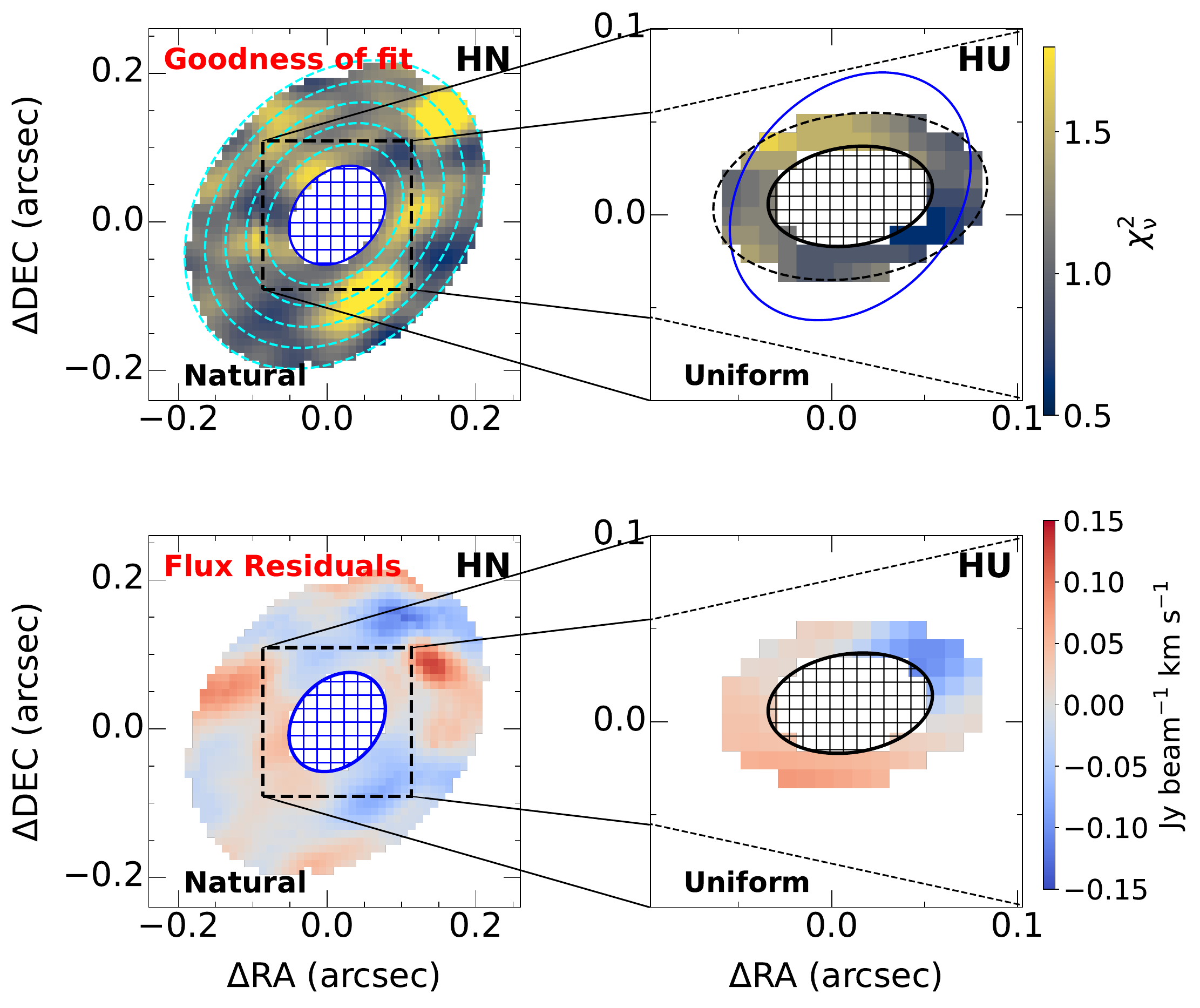}
	\caption{The spatial $\chi^{2}_{\rm \nu}$ ($upper$), and integrated flux residuals ($bottom$) between pixel by pixel spectra fitting and zero-moment map. The left- and right-column plots are for the HN and HU data cubes (see Table~\ref{data cube}), respectively. The considered regions are a series of concentric elliptical rings for the outflow isolation (five rings for HN separated by the cyan dashed lines and one ring for HU marked with a black solid-dashed line;
    see Section \ref{spectra_fitting} for details), with the pixels detected at least 3$\sigma$ in the zeroth moments (M0) for both data cubes.
    The blue hatches in the left-column panels are the inner regions we only consider for the HN (corresponding to $r \lesssim$ 500 pc), while the black hatches are the central beams of the HU for the right-column panels.}
\label{fig: redchi2 and flux residual1}
\end{figure*}

Paper I spatially split the HU and HN in a series of concentric elliptical rings to isolate the kinematics between host turbulence and outflows. The analysis used the HU within a radius of 0.074$''$ (480 pc), and the HN on larger scales up to a radius of 0.23$''$ (1.5 kpc). The central ellipse from the HU has a size equal to the beam of the observations (0.089$^{\prime\prime}$ $\times$ 0.053$^{\prime\prime}$, PA = -81.7 deg) and the first concentric ring ($U_{\rm R1}$) comes from the same data cube and has an inner radius equal to the beam size and a width 1/3 the size of the beam in each axis. The next five rings are drawn from the HN. 
Each ring has a width 1/8 the size of the deconvolved size of the galaxy in each axis (0.25$^{\prime\prime}$ $\times$ 0.19$^{\prime\prime}$ with PA = 138 deg, see Section 10 of Paper I). The inner ellipse of the first ring of the HN rings has major and minor axes of 0.22$^{\prime\prime}$ (1.44 kpc) and 0.17$^{\prime\prime}$ (1.11 kpc), and the outer final ring has major and minor axes of 0.46$^{\prime\prime}$ (3.0 kpc) and 0.35$^{\prime\prime}$ (2.3 kpc). The ring configurations are shown in Figure \ref{fig: redchi2 and flux residual1}.

Paper I then modeled the integrated line emission in each ring as a combination of Gaussian functions (i.e., ring fitting). Specifically, we adopted one Gaussian function centered at the systemic velocity of the host to model the dynamics of the non-outflowing gas, and then added Gaussian functions with different velocity offsets (at least $+/-$200 km$~\rm s^{-1}$ from the systemic velocity of the host) to model the outflowing gas.
The total number of Gaussian functions was determined by successively adding functions until no significant improvements were identified in the $\chi^2$ per degree of freedom statistic.
No outflows were fitted to the central resolution element as their contribution is not detected. Paper I found two redshifted and one blueshifted outflows were needed in all the rings of the HN, while only a single redshifted outflow was needed to model the emission in the rings of the more centrally concentrated HU.

To isolate the outflows at each position in the high-resolution data cubes, here we further perform pixel-by-pixel spectral fitting across the [C{~\sc ii}] line, focusing on the rest-frame wavelength range 157.3--158.1 $\mu$m and using Gaussian functions.
To regularize the fits throughout all the pixels, considering in particular that many of them have relatively low SNRs, we start from the results of the best-fit within the rings, presented in Paper I. Direct pixel-by-pixel analysis of interferometric data (like ALMA) is inherently uncertain because the value of each pixel is not independently measured but is highly interdependent with others due to the image reconstruction process. This interdependence introduces significant uncertainty into localized pixel analysis. Performing ring fitting first helps mitigate this by establishing spatially constrained, physically-motivated global model, which represent the average properties for gas dynamics on certain spatial scales.
Specifically, we fix the number of Gaussian functions for each pixel to the results of the corresponding ring as well as their central velocities and dispersions. We then adjust the amplitude of each Gaussian component for each pixel independently.

Figure \ref{fig: redchi2 and flux residual1} shows the spatial distributions of $\chi^2_{\nu}$ and flux residuals for fitting the spectrum in each pixel of the two data cubes based on the central wavelengths and widths found in each component in the ring fitting of Paper I (see their Table S3).
Overall, our model fits the data well, with $\chi^2_{\nu}<1.5$ in most pixels (see the left panels of Figure \ref{fig: redchi2 and flux residual1}). Note that our results for the HN are not qualitatively affected by the two small regions at the southwest and northwest with $\chi^2_{\nu}>1.5$ which we discuss further in Section \ref{special_two_region}.
Note as well that the flux residuals are significantly lower than the RMS of 0.085 and 0.146 Jy $\rm km~s^{-1} beam^{-1}$ of the M0 maps for the HN and HU, respectively.


\begin{figure*} [tbp!]
\centering
\includegraphics[width=0.8\columnwidth]{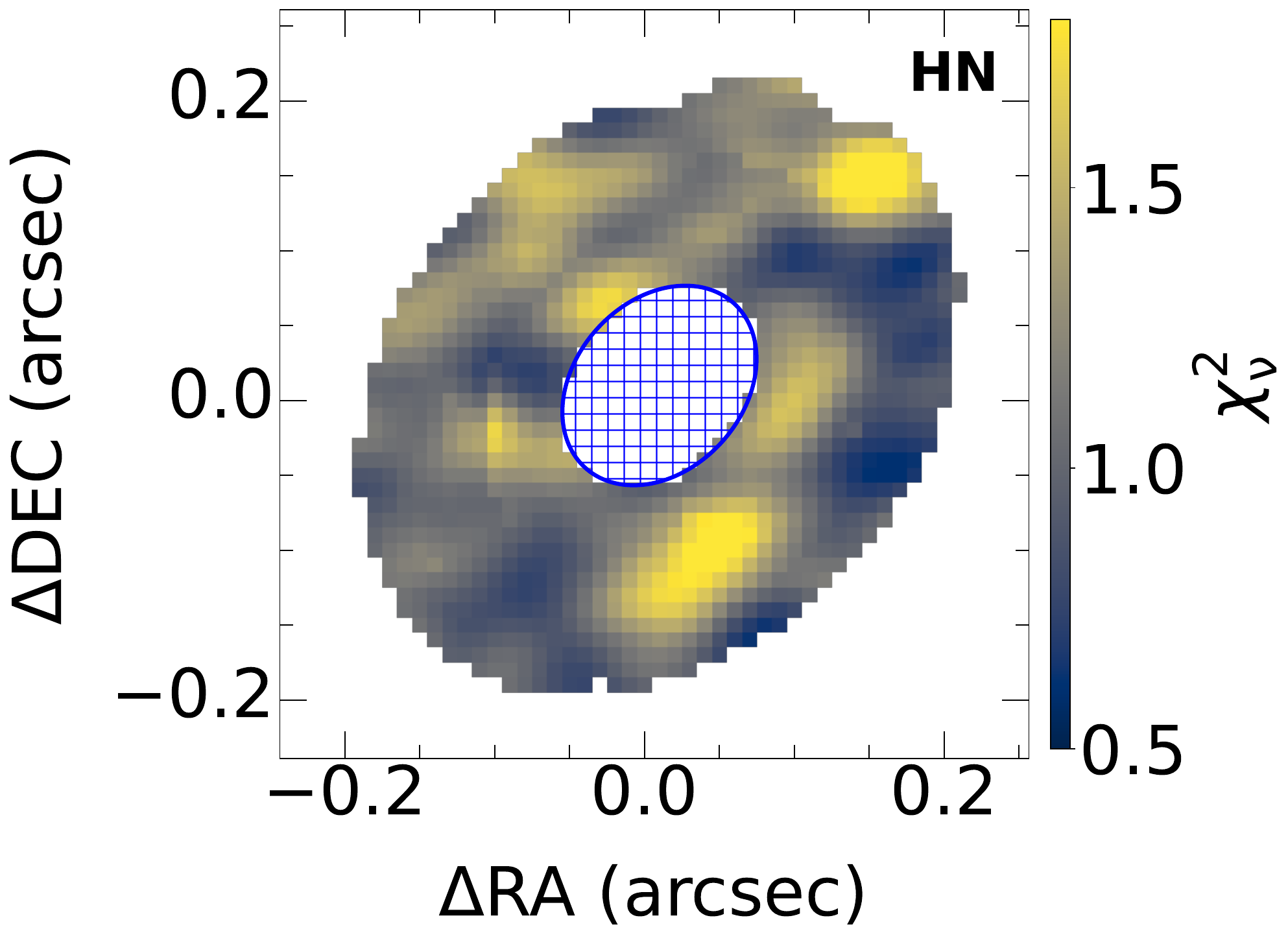}
\includegraphics[width=0.8\columnwidth]{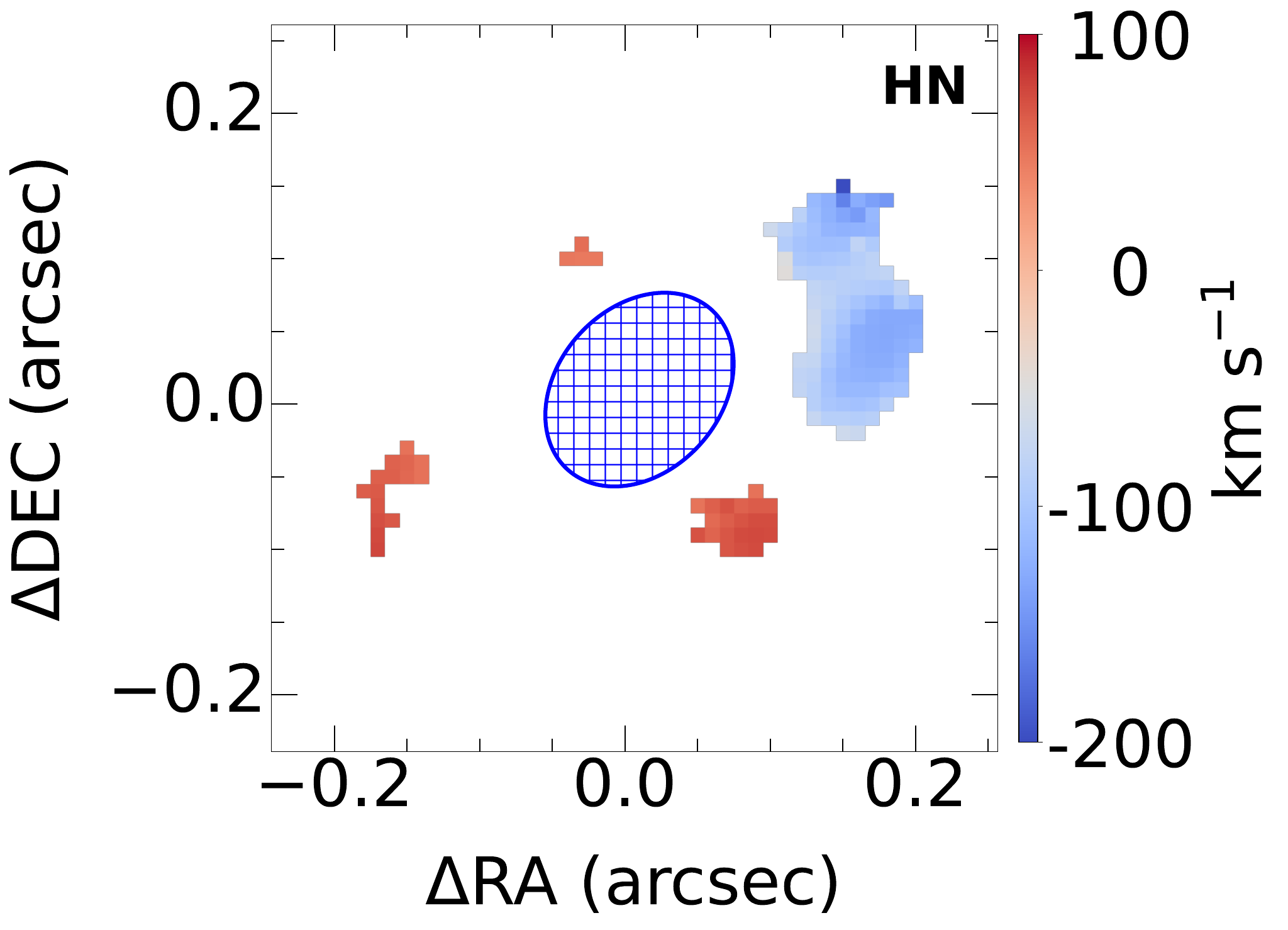}\\
	\caption{Rotation contamination checked by freeing the centroid of the host component from the systematic velocity in the HN. The left panel shows the updated $\chi^{2}_{\rm \nu}$ while the right one shows the centroid for the host component. The right panel only shows the regions with significant improvements with $P_{\rm value} <$ 0.01 indicated by an F-test. The plot style and considered regions are the same as in Figure \ref{fig: redchi2 and flux residual1}.}
\label{fig: shift}
\end{figure*}

\begin{figure*} [tbp!]
\centering
\includegraphics[width=0.8\columnwidth]{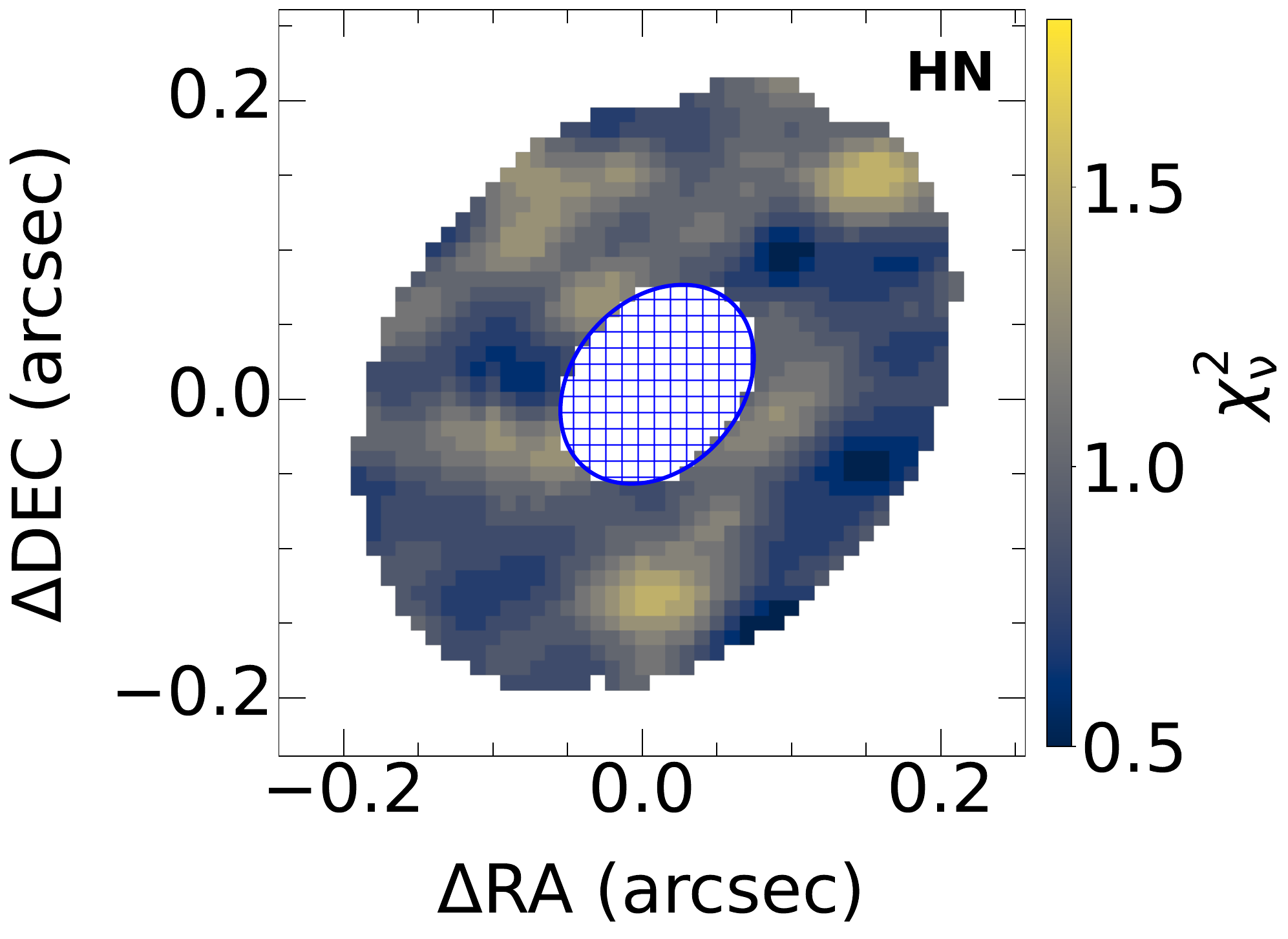}
\includegraphics[width=0.8\columnwidth]{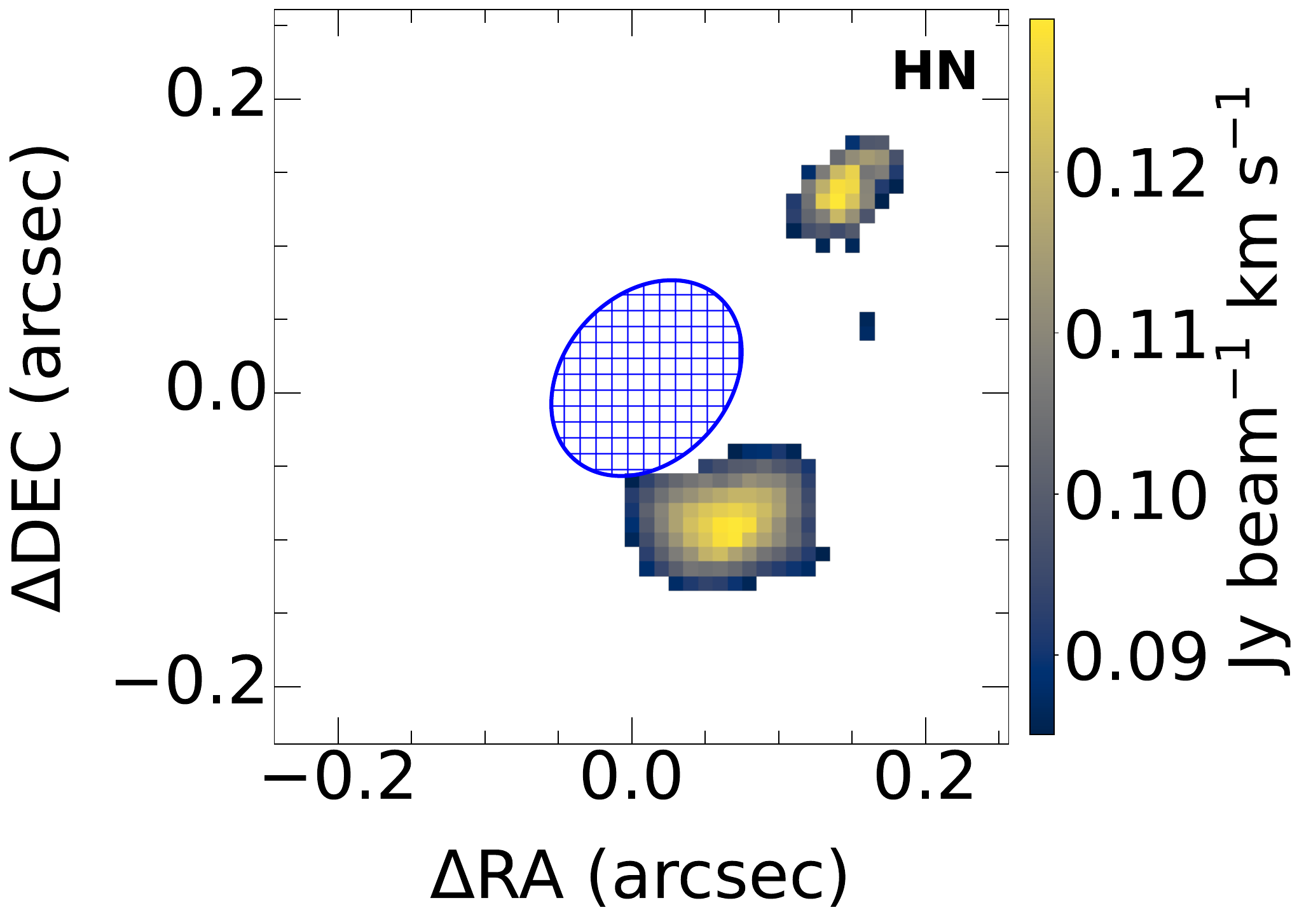}

	\caption{Results of including two narrow extra Gaussians with the goal of explaining  the northwest and southwest regions with high $\chi^{2}_{\rm \nu}$ in the upper left panel of Figure \ref{fig: redchi2 and flux residual1}. The left panel shows the updated $\chi^{2}_{\rm \nu}$ while the right panel shows the emission from the two extra components. The right panel only shows the regions with significant improvements with $P_{\rm value} <$ 0.01 indicated by an F-test. The plot style and considered regions are the same as in Figure \ref{fig: redchi2 and flux residual1}.}
\label{fig: extra}
\end{figure*} 

\subsection{Rotation contamination} \label{rotation_conmination}
Analysis of the position-velocity (PV) diagram for HN in Paper I shows that there are relatively symmetrical residuals with velocity less than 200 $\rm km~s^{-1}$ along the major-axis after subtracting a dispersion dominated model. This   
suggests some level of rotation in the inner regions of W2246--0526. Although the kinematics in W2246--0526 are dominated by dispersion, we consider here a simple test to see if the lack of rotation in the model presented in Section \ref{spectra_fitting} of this work for the HN may bias our results.

For this test we simply free the centroid for the host velocity distribution components in pixel-by-pixel fitting, which had been fixed to the systematic velocity. Shifts in the centriod would effectively account for a rotational component.
In Figure \ref{fig: shift}, we update the $\chi^2_{\nu}$ map presented in Section \ref{spectra_fitting} and also show the spatial distributions of the host centroid parameter. For the latter, we only show the pixels with an F-test indicating a statistically significant improvement ($P_{\rm value} <$ 0.01) by allowing these velocity shifts.  
There are some improvements to the $\chi^2_{\nu}$ map, but the regions where the extra free parameter is needed are not distributed in the symmetric manner that would be expected for rotation. The improvements are only observed in the outermost regions and may just correspond to refinement of the outflow parameters, or to weak rotation that is only detected on larger spatial scales (as suggested by \citealt{2016ApJ...816L...6D} with the lower resolution [C{~\sc ii}] data), although we argue against this later in the Section \ref{comparison_moderate}. Regardless, our results are not qualitatively affected by not taking rotation into account.

\subsection{Regions with poor $\chi^2_{\nu}$} \label{special_two_region}

Figure \ref{fig: redchi2 and flux residual1} shows two regions in the HN data cube, one to the southwest and one to the northwest that show significantly larger $\chi^2_{\nu}$ values (i.e., $\chi^2_{\nu}>1.5$). 

We find through inspection that an additional Gaussian component with a center of about 80 (-144) $\rm km~s^{-1}$ and a width of 75 (50) $\rm km~s^{-1}$ is needed to model the emission from the integrated spectrum in the southwest (northwest) region. We therefore run a new test where we allow for these additional components (with fixed width and central wavelength), updating the best-fit map presented in Section \ref{spectra_fitting}.

The resulting $\chi^{2}_{\rm \nu}$ map and the emission of the extra components are shown in Figure \ref{fig: extra}. The improvements to the $\chi^2_{\nu}$ map are significant, with the emission concentrated in the two previously identified regions (indicated by F-test).
These low-velocity, narrow components are probably associated with either giant gas clumps, or small galaxies merging with W2246--0526. Alternatively, they could be outflows close to perpendicular to the line of sight, and hence have lower projected velocities than the minimum we have defined for modeling outflows.
The total outflow emission (encompassing both red‑ and blue‑shifted components) would only increase by 0.2\% if we add these new components.

\section{Discussion}

\begin{figure*}[tbp!]
\centering
\includegraphics[width=1.\columnwidth]
{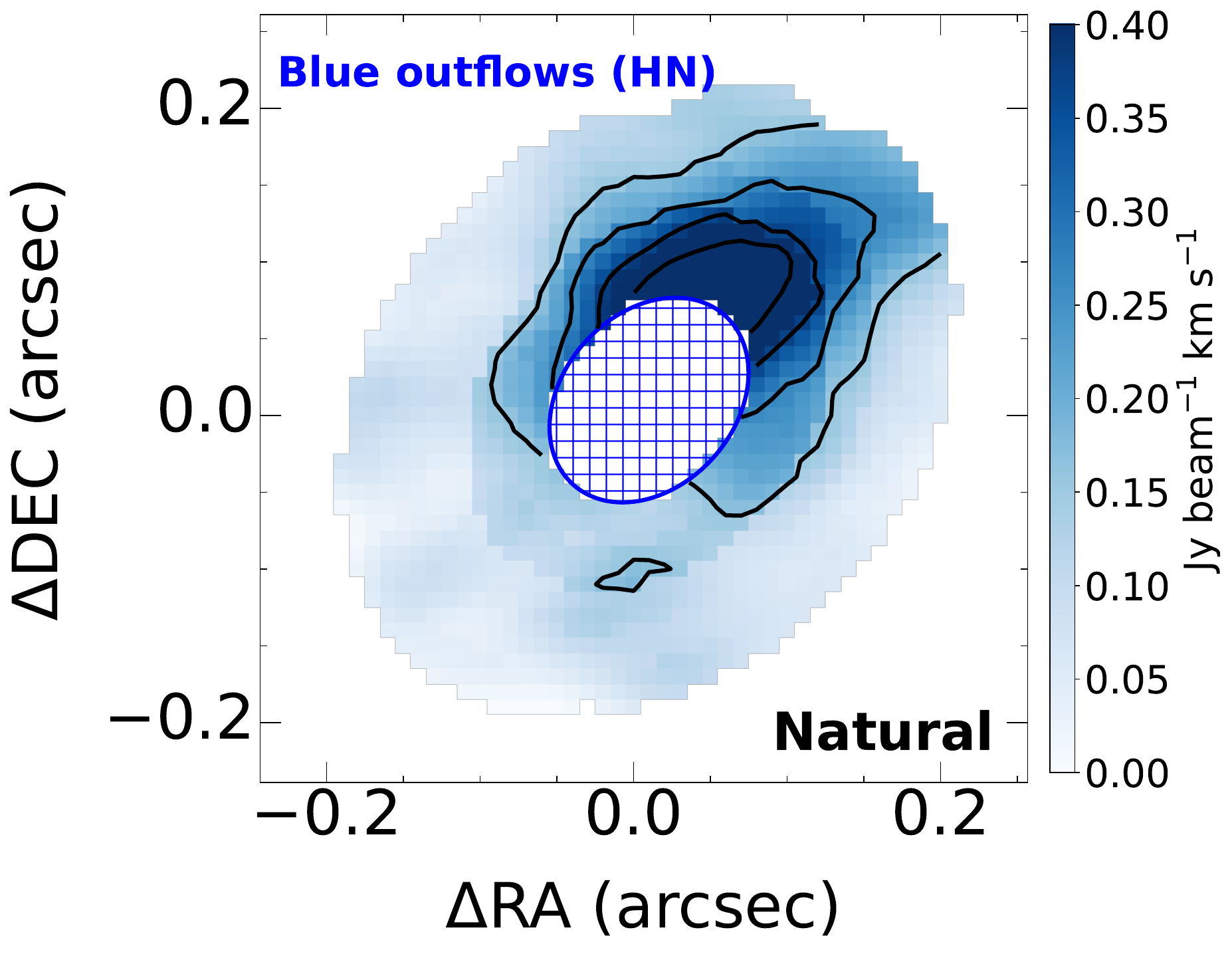}\\
\includegraphics[width=1.4\columnwidth]
{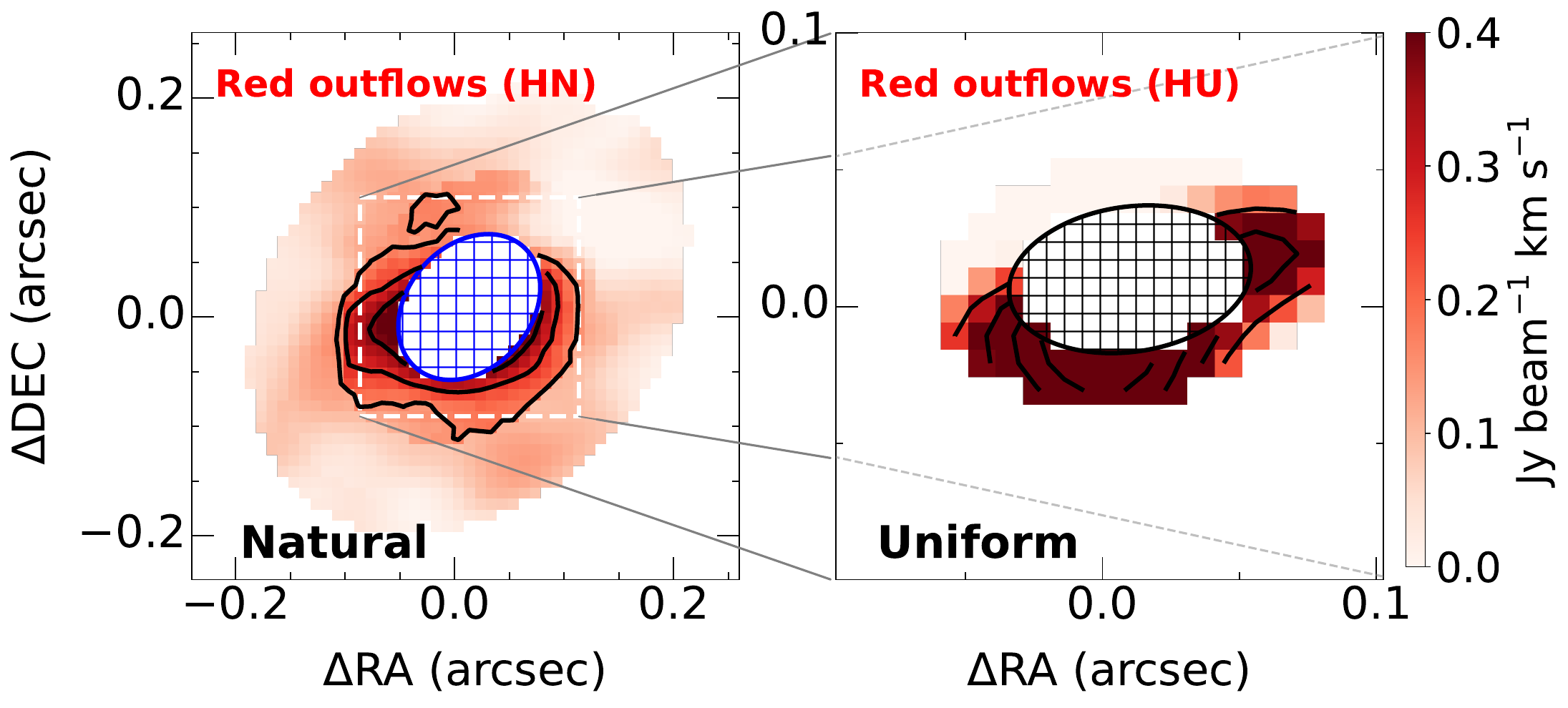}

\caption{The zero moment (M0) for asymmetrical nuclear outflows within a radius of 0.23$\arcsec$ ($\sim$ 1.5 kpc) isolated through the pixel by pixel routine for both HU and HN.
The black contours are at $(3, 5, 7, 9)\sigma$. The plot style and considered regions are the same as in Figure \ref{fig: redchi2 and flux residual1}.}
\label{fig: outflows_the zero moment}
\end{figure*} 

\begin{figure}[htbp!]
\centering
\includegraphics[width=1.\columnwidth]{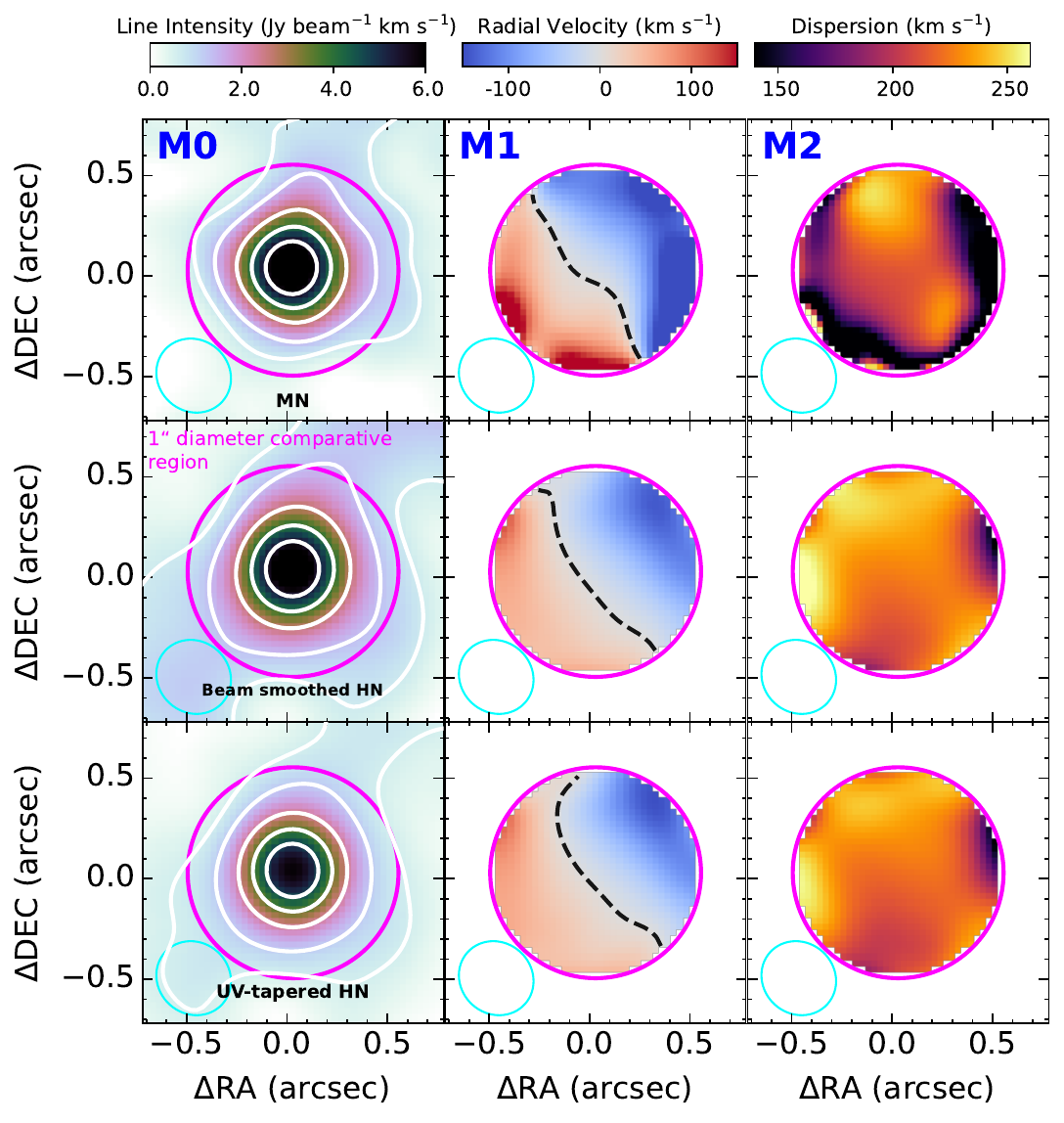}
	\caption{[C{~\sc ii}] moment maps (M0, M1 and M2) derived from three cubes: the top row shows the original moderate-resolution data (beam FWHM of 0.385$^{\prime\prime}$ $\times$ 0.355$^{\prime\prime}$ with PA = $48^{\circ}$ shown as a cyan ellipse in the lower left corner of each map; \citealt{2016ApJ...816L...6D,2021A&A...654A..37D}), while the middle and bottom rows show our high-resolution data reprocessed to match the moderate-resolution beam using restore beam and UV-taper in {\tt{CASA}}, respectively. Magenta circles ({\tt{1$^{\prime\prime}$}} in diameter) correspond to the scale that maximally encompasses the reliable detection in the high-resolution data convolved with a synthesized Gaussian beam comparable to the moderate-resolution data. Contours on M0 maps represent 0.1, 0.2, 0.4, 0.6, and 0.8 of the peak flux for the respective data cubes. M1 and M2 maps only display pixels within the {\tt{1$^{\prime\prime}$}} diameter region. The dashed lines on the M1 maps denote 0 $\rm km~s^{-1}$.
    Within the magenta circle, the [C{~\sc ii}] kinematics show consistency across all cubes.
     }
\label{fig: restorebeam}
\end{figure}

\subsection{Asymmetry AGN nuclear outflows} \label{Asymmetry} 
Figure \ref{fig: outflows_the zero moment} shows the spatial distribution of the integrated flux of the red-shifted and blue-shifted outflows in all pixels from the high-resolution data cubes where they are detected above at least 3$\sigma$ (measured jointly for the two red-shifted outflows). Here, $\sigma$ corresponds to the RMS\footnote{Here, the RMS for [-720, 0] and [0, 720] $\rm km~s^{-1}$ is the same.} of the collapsed data cube in the range [0,720] $\rm km~s^{-1}$  ([-720, 0] $\rm km~s^{-1}$) for the red (blue) outflows, namely, 0.053, 0.146 Jy~beam$^{-1}$ km $\rm s^{-1}$ for HN and HU, respectively. In the HN, the blue outflowing gas is collimated towards the northwest, while the red outflowing gas is distributed along multiple directions, similar to what is seen in the top panel of Figure \ref{M1_outflows}.
Both appear to originate from the central regions of W2246--0526, with the red outflows peaking at much smaller radii.
The red outflowing gas detected in the HU seems to be the base of the red outflows detected in the HN.

\subsection{Nuclear outflows in the moderate-resolution observations} \label{comparison_moderate}

As mentioned previously, rotation does not appear to be significant in the high spatial resolution data, but rather the observed kinematic signatures in the first and second moments of the [C{~\sc ii}] emission are driven by outflowing gas. This contrasts with the conclusions of \cite{2016ApJ...816L...6D}, who suggested rotation may be present in their moderate resolution, shallower [C{~\sc ii}] data. Since the data cube of \cite{2016ApJ...816L...6D} covers a region significantly larger than the MRS of $0.52''$ of the high-spatial resolution data, such components may simple be absent from the latter. We consider here the potential impacts of the detected outflows on the moderate resolution observations and test whether they can explain the kinematic patterns observed by \cite{2016ApJ...816L...6D}.

To this end, we synthesize two moderate-resolution data cubes from the high-resolution data, one using the {\tt{CASA}} restore beam function (i.e., beam smoothing) and the other one using a UV-taper. In both cases, we 
match the moderate-resolution beam FWHM of 0.385$^{\prime\prime}$ $\times$ 0.355$^{\prime\prime}$ with PA = $48^{\circ}$.
As expected, the gas kinematics of the newly
created cubes are similar, as the UV-taper method will not recover significantly
more extended [C{~\sc ii}] emission than beam smoothing method since the extent of the detected emission from HN is already close to the MRS.
This was done to properly compare these cubes, and any missing components that exceed the MRS will still be absent. 
For a fair comparison, 
the three moments of the newly created (middle and bottom panels of Figure \ref{fig: restorebeam}) and the moderate-resolution (top panels of Figure \ref{fig: restorebeam}) cubes are both collapsed within the [-570--390] $\rm km~s^{-1}$ velocity range, which encompasses the most significant [C{~\sc ii}] emission detected in the latter cube. 
Meanwhile, the {\tt{1$^{\prime\prime}$}} diameter comparative region for the kinematics between these two data cubes corresponds to the scale that maximally encompasses the reliable detection in the newly created moderate-resolution data cube. This covers 93$\%$ of the [C{~\sc ii}] emission detected in the moderate-resolution data (\citealt{2016ApJ...816L...6D,2021A&A...654A..37D}).

Figure \ref{fig: restorebeam} compares kinematics between the high-resolution [C{~\sc ii}] observations and the moderate-resolution observations presented by \cite{2016ApJ...816L...6D,2021A&A...654A..37D}.
Within a {\tt{1$^{\prime\prime}$}} diameter circle centered the peak of the emission, the three data cubes show very similar kinematics: namely, velocity gradients between -150 and 100 $\rm km~s^{-1}$ along the northwest--southeast direction, and a nearly uniform dispersion distribution with a high turbulence of $\sigma \approx$ 170 -- 250 $\rm km~s^{-1}$. 
These comparisons suggest that the velocity gradient observed in the moderate-resolution data is most likely due to the nuclear [C{~\sc ii}] outflows detected in our high-resolution observations rather than being caused by rotation. 

\begin{figure}[t]
\centering
\includegraphics[width=1.\columnwidth]{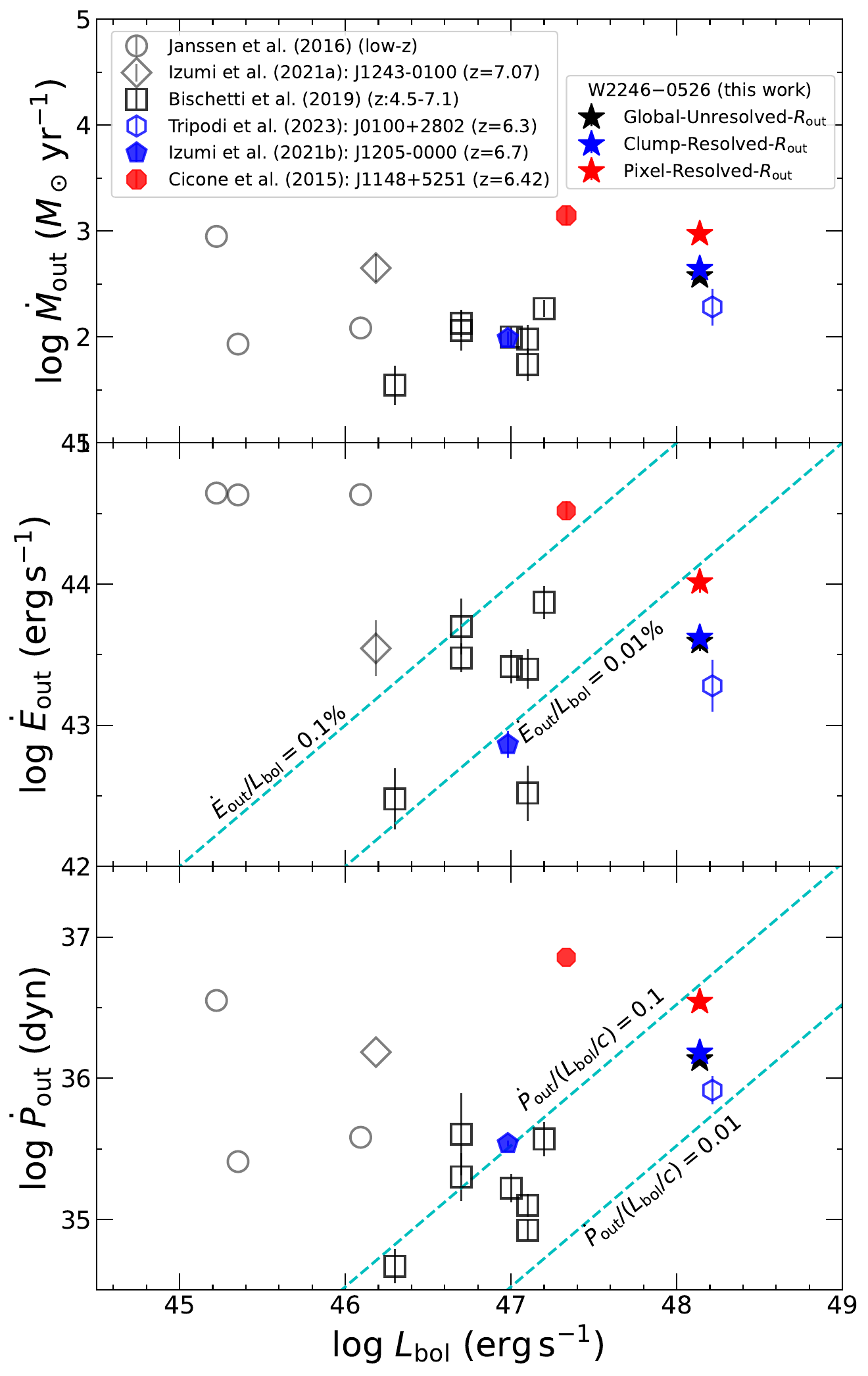}
	\caption{Atomic gas outflow energetics traced by [C{~\sc ii}] emission for W2246--0526 and literature quasars. The same colors stand for same method estimates (see section \ref{energetics} and Tables \ref{tab:method1}, \ref{tab:method2}, and \ref{tab:method3}). Soild and open symbols represent obscured and un-obscured quasars, respectively.
 The four gray symbols correspond to sources that suffer from large uncertainties due to unknown/upper-limit $R_{\rm out}$ values.}
\label{fig: outflows}
\end{figure}

\subsection{Nuclear outflow properties} \label{energetics}
We estimate the outflowing atomic gas mass from the luminosity of the isolated [C{~\sc ii}] outflows ($L_{\rm [C{~\sc II}]}$) following the approach taken by a number of previous studies \citep{2010ApJ...714L.162H,2012MNRAS.425L..66M,2015A&A...574A..14C,2020A&A...633A..90G,2024A&A...682A..54T}. Specifically, we assume that $L_{\rm [C{~\sc II}]}$ is related to the mass of neutral hydrogen gas, $M_{\rm out}$, by :

\begin{equation}\label{mout_mass}
\begin{split}
    \frac{M_{\rm out}}{\rm M_{\odot}} =    
    0.77\biggl(\frac{0.7L_{\rm [C{~\sc II}]}}{L_{\odot}}\biggr)\biggl(\frac{1.4\times 10^{-4}}{X_{C^+}}\biggr) \\ \frac{1+2e^{-91{\rm K}/T}+\frac{n_{\rm crit}}{n}}{2e^{-91{\rm K}/T}},
\end{split}
\end{equation}

\noindent where $X_{C^+}$, $T$, $n$, and $n_{\rm crit}$ are the [C{~\sc ii}] abundance per hydrogen atom, the gas temperature, the gas density, and the critical density of [C{~\sc ii}] $\lambda$157.7$\mu$m ($\sim 3 \times 10^3$ cm$^{-3}$). Following \cite{2012MNRAS.425L..66M} and \cite{2020A&A...633A..90G}, we adopt $1.4\times 10^{-4}$ and 200 K for  $X_{C^+}$ and T, respectively, which are typical values for photodissociation regions (PDRs). However, as discussed in Paper I, the gas temperature in the nuclear region, within $\sim$ 0.08$''$ ($520\,\mathrm{pc}$), may be higher since X-ray-dominated regions (XDRs) there are expected to dominate the gas excitation rather than PDRs. This is suggested by the agreement in the dispersion profile of [C~{\sc ii}] and CO (12--11).
Beyond $\sim$ 0.08$''$ ($520\,\mathrm{pc}$), the
dispersion profiles of [C~{\sc ii}] and CO (12--11) diverge,  implying the main excitation mechanisms become PDRs for [C~{\sc ii}] and shocks for CO (12-11). 
Therefore, the gas mass for the nuclear [C~{\sc ii}] red-shifted outflows seen in [C~{\sc ii}] HU may be slightly overestimated. Nevertheless, the inferred $M_{\rm out}$ depends only weakly on $T$, as increasing $T$ from 200 to 1000 K reduces $M_{\rm out}$ by just 15\%. We therefore keep $T$ $=200\,\mathrm{K}$ to facilitate direct comparison with the literature.
Following Paper I, we assume $n\gg n_{\rm crit}$, as the nuclear gas density in W2246--0526 can significantly exceed the [C~{\sc ii}] critical density (see Section 7.3 of Paper I). This assumption is also widely adopted in the literature when the exact density is unknown \citep[e.g.,][]{2021ApJ...908..235I}, as it prevents overestimating $M_{\rm out}$.

Based on the $M_{\rm out}$ estimate, we compute three different quantities: the outflow mass rate $\dot{M}_{\rm out}$, the kinetic power of the outflow $\dot{E}_{\rm out}$, and the momentum flux $\dot{P}_{\rm out}$. We also compute the corresponding kinetic power load factor ($\dot{E}_{\rm out}$/$L_{\rm bol}$) and momentum load factor ($\dot{P}_{\rm out}$/($L_{\rm bol}$/c)).
To do so, we apply three methods, distinguished solely by how they define the outflow radius $R_{\rm out}$, i.e., Global method, Clump method, and Resolved method.
For all the methods, we obtain estimates by only considering pixels on the outflow maps shown in Figure \ref{fig: outflows_the zero moment} with emission significance at $\ge$ 3$\sigma$ (see details in Section \ref{Asymmetry}) for the red (derived from both data cubes) and blue outflows. We propagate the uncertainties of velocity and $L_{\rm [C{~\sc II}]}$ to the calculation of outflow energetics.
The results are listed in Tables \ref{tab:method1}, \ref{tab:method2} and \ref{tab:method3}.  

The \textit{``Global''} method is the standard approach in the literature for spatially unresolved outflows. It treats the outflows as a single component with one global radius and one characteristic velocity ($v_{\rm out}$). Here $v_{\rm out}$ is commonly estimated as $v_{\rm out}=|V_{\rm centroid}|+{\rm FWHM}_{\rm outflows}/2$ for [C{~\sc ii}] \citep[e.g.,][]{2019A&A...630A..59B}. Equations (\ref{mout}), (\ref{eout}) and (\ref{pout}) are used to estimate the outflow energetics:


\begin{equation}\label{mout}
    \dot{M}_{\rm out} = \frac{v_{\rm out}\times M_{\rm out}}{R_{\rm out}}
,\end{equation}

\begin{equation}\label{eout}
    \dot{E}_{\rm out} = \frac{1}{2} \dot{M}_{\rm out}\times{v_{\rm out}^{2}}
,\end{equation}

\begin{equation}\label{pout}
    \dot P_{\rm out} = \dot M_{\rm out}\times v_{\rm out}
,\end{equation}

We estimate the total [C~{\sc ii}] emission, \(L_{\rm [C~{\sc II}]}\), of the red and blue outflows by summing the fluxes where the outflows are detected at \(\ge 3\sigma\) significance (see Figure \ref{fig: outflows_the zero moment}). Adopting a more permissive \(\ge 1\sigma\) threshold to capture diffuse outflow emission would only increase the energetics estimates by a factor of 1.6 for the \textit{``Global''} and \textit{``Clump''} methods, and by a factor of 1.4 for the \textit{``Resolved''} method. This would not qualitatively affect our results.
The luminosities and corresponding gas masses are shown in Table \ref{tab:method1}. 
We use the median $v_{\rm out}$ derived from the modeling in Section \ref{spectra_fitting} for the red and blue outflows of 577 $\pm~39$ $\rm km~s^{-1}$, and $R_{\rm out}$ = 1.5 kpc (0.23$\arcsec$),  corresponding to the largest distance at which we identify outflowing gas. 

The \textit{``Clump''} method can be used when distinct outflow clumps can be identified \citep[][]{2021ApJ...908..235I}. Each clump has its own dynamical timescale $\tau_{\rm dyn}$ = $R_{\rm out}$/$v_{\rm out}$, and $v_{\rm out}$ is estimated in the same manner as before. We treat the blue and the two red outflow components as separate clumps (combining the low-velocity red components from both data cubes). For each clump, $v_{\rm out}$ is taken from the median ring-fit values (Table S1 in Paper I), and we adopt the \(R_{\rm out}\) value that encloses 90\% of the total flux on the outflows' M0 map shown in Figure~\ref{fig: outflows_the zero moment}. This threshold effectively captures the bulk spatial extent of each clump by including the diffuse emission. Here, we estimate $\dot{M}_{\rm out}$ as: \begin{equation}
    \dot{M}_{\rm out} = \frac{M_{\rm out}}{\tau_{\rm dyn}}
,\end{equation}
while $\dot{E}_{\rm out}$ and $\dot{P}_{\rm out}$ are estimated using equations (\ref{eout}) and (\ref{pout}). 

The \textit{``Resolved''}  method uses the full spatial distribution of the outflows following \cite{2015A&A...574A..14C}. 
They identified each clump in the channel maps of the IR bright QSO J1148+5251 and estimated $\tau_{\rm dyn}$ based on the radial extension and the average velocity of the corresponding channel. Here we instead estimate the corresponding energetics in pixel space for the spatially-resolved outflows isolated in the previous sections to achieve a similar effect. Compared with identifying clumps in the channel maps, our method here avoids underestimating the energetics of W2246-0526 since a significant part of its outflow emission cannot be directly identified from the low-velocity channel maps, or has a clear clumpy distribution.
For every pixel, we set $R_{\rm out}$ as its distance from the geometric center of the total [C {\sc ii}] emission, and assign $v_{\rm out}$ from the ring-fit centroid of that pixel's parent ring.

Importantly, all three methods yield the same total $M_{\rm out}$ and similar $v_{\rm out}$ when combining the red and blue outflows. As a result, the first two methods give nearly identical $\dot{M}_{\rm out}$, $\dot{E}_{\rm out}$ and $\dot{P}_{\rm out}$, while the pixel-resolved method produces significantly larger values with a factor of $\sim$ 2 due to the differences in $R_{\rm out}$.

Our nuclear-only estimates do not account for the contribution from the extended blue outflows shown in the HLN (see Section~\ref{combine_deep_cii} for details). However, adopting the \textit{``Global''} and \textit{``Clump''} methods yields only a mild reduction in the total outflow energetics (\(\dot{M}_{\rm out}\), \(\dot{E}_{\rm out}\), and \(\dot{P}_{\rm out}\)) when considering the extended blue outflows shown in the HLN. So, our primary conclusions remain qualitatively unchanged. For these two methods, this mild reduction arises from the competing effects between the mass enhancement and the spatial extension of the blue outflows (see Equation 2). 
This is expected since the nuclear (HN) emission is about 40\% of the HLN based on a comparison of the HN and HLN integrated emission of the blue shifted gas within [-640, -420] km~s$^{-1}$ shown in Figure 1. Here we assume the blue-shifted gas of HLN is associated the blue outflows, although we cannot clearly
separate the dynamical contribution of the merger between the QSO-host and the northwestern merging companion galaxy from the blue outflows at present (see the detailed discussions in Section \ref{combine_deep_cii}).
This implies that the total blue outflow mass in the HLN is about \(2.5\) times that of the nuclear region. However, \(R_{\mathrm{out}}\) of the entire blue outflow (\(1.48\arcsec (9.6~\mathrm{kpc}\))) is almost \(6.4\) times larger than that of the nuclear region (\(0.23\arcsec (1.5~\mathrm{kpc}\))). Taking these differences in mass and extent into account, and the estimated mass ratio of the red and blue outflows detection in HN (see Table~3), we find that when considering those extended blue outflows, the total energetics of $\dot{M}_{\rm out}$, $\dot{E}_{\rm out}$ and $\dot{P}_{\rm out}$ decrease by a factor of 1.4 for the \textit{``Clump''} method, and by a factor of 3.5 for the \textit{``Global''} method, respectively. These reduction factors become 1.2 and 1.4, respectively, if we further consider contributions of host-galaxy emission over to the blue-shifted gas collapsed from the \([-640, -420]\) km~s\(^{-1}\) channels in the HN. This host contribution may be negligible in the HLN because the host emission is highly concentrated in the nuclear region. Here the relative blue and host contributions we considered are inferred from the pixel-by-pixel fitting results in the HN for the regions covered by the blue outflows' structures.
We further emphasize that the \textit{``Global''} method for resolved outflows is coarse, as this method is commonly used for the unresolved outflows.
A detailed pixel-by-pixel spectral fitting of the HLN to precisely quantify the mass of the entire blue outflows and the total outflow energetics for these two methods is beyond the scope of this paper and will be presented in future work (D\'iaz-Santos et al., in preparation).

Figure \ref{fig: outflows} compares outflow energetics traced by [C{~\sc ii}] ($\dot{M}_{\rm out}$, $\dot{E}_{\rm out}$ and $\dot{P}_{\rm out}$) in W2246--0526 to other quasars in the literature. Specifically, it shows estimates from \cite{2019A&A...630A..59B} based on stacked analysis of different subsamples (i.e., separating the parent sample into AGN luminosity bins, SFR bins and [C{~\sc ii}] width bins) of a sample of 48 luminous and hyper-luminous quasars with $L_{\rm bol} \ge$ 10$^{46}~\rm erg~s^{-1}$ at 4.5 $<$ $z$ $<$ 7.1 with ALMA [C{~\sc ii}] observations. \cite{2019A&A...630A..59B} find very broad [C{~\sc ii}] wings tracing the presence of outflows with velocities in excess of 1000 $\rm km~s^{-1}$. Additionally, we show the results of \cite{2015A&A...574A..14C}, who present deep IRAM Plateau de Bure Interferometer [C{~\sc ii}] observations of the IR bright QSO J1148+5251 ($L_{\rm bol}$ = 1$~\times~$10$^{47}~\rm erg~s^{-1}$ at $z$ = 6.42). \cite{2015A&A...574A..14C} find a large fractions of the gas is at high velocities, up to 1400 $\rm km~s^{-1}$, suggesting an outflow. Figure \ref{fig: outflows} also shows the results of \cite{2021ApJ...908..235I,2021ApJ...914...36I}, who used ALMA observations to detect [C{~\sc ii}] outflows in the QSOs J1205$-$0000 at $z$ = 6.7 (red quasar, $L_{\rm bol}$ = 8.3$~\times~$10$^{46}~\rm erg~s^{-1}$) and J1243+0100 at $z$ = 7.07 ($L_{\rm bol}$ of 1.4$~\times~$10$^{46}~\rm erg~s^{-1}$). These quasars are part of the Subaru High$-$z Exploration of Low-luminosity Quasars (SHELLQs) sample. \cite{2021ApJ...908..235I,2021ApJ...914...36I} find complex and broad [C{~\sc ii}] emission (FWHM $\sim$ 630--780 $\rm km~s^{-1}$), and a broad [C{~\sc ii}] wing ($\simeq$ 997 $\rm km~s^{-1}$), respectively. \cite{2024A&A...682A..54T} detected a broad [C{~\sc ii}] blueshifted component with ALMA in QSO J0100+2802 ($L_{\rm bol}$ = 8.5$~\times~$10$^{47}~\rm erg~s^{-1}$; $z$ = 6.3) which is the most optically luminous QSO known at $z$ $>$ 6. Finally, we also consider the 14 low-$z$ bright ultraluminous infrared galaxies (ULIRGs) in \cite{2016ApJ...822...43J}, which show [C{~\sc ii}] broad wings in observations by the Herschel Space Observatory. For this sample, we only use three galaxies (IRAS F10565+2448, IRAS F14348-1447 and Mrk231; $L_{\rm bol}$ = 3.8, 2.2 and 15 $\times$ 10$^{45}~\rm erg~s^{-1}$, respectively) which have consistent Gaussian model fitting results of outflows (i.e., for the lines' center, width and flux) when choosing the different continuum windows. Due to a lack of ${R}_{\rm out}$ information, we follow \cite{2019MNRAS.483.4586F} and instead use the spatial extent of CO to estimate $\dot M_{\rm out}$ for these three galaxies.
When compared to these quasars, W2246--0526 has some of highest mass outflow rates measured, as well as some of the highest energy and momentum outflow rates. 

However, four objects (indicated by the light black symbols in Figure \ref{fig: outflows}, i.e., from \citealt{2016ApJ...822...43J, 2021ApJ...908..235I}) lack exact outflow sizes and rely on upper limits of $R_{\rm out}$ (0.36--1.3 kpc) that could potentially underestimate their energetics values. 
Hence, their true energetics could significantly exceed those of W2246--0526. However, our estimates for W2246--0526 are biased low because its higher $L_{\rm bol}$ (through the $R_{\rm out}$--$L_{\rm bol}$ relation, e.g., \citealt{2017ApJ...837...91B}) implies a larger $R_{\rm out}$. If we were to use the same $R_{\rm out}$ upper limits as adopted for those four quasars, our $\dot{M}_{\rm out}$, $\dot{E}_{\rm out}$, and $\dot{P}_{\rm out}$ estimates from the \textit{``Resolved''} method would all increase by 0.06--0.6 dex.

\begin{table}
    \caption[]{Outflow energetics for Global method}
    \label{tab:method1}
    $$
    \begin{array}{lll}
        \hline
        \noalign{\smallskip}
        \mathrm{parameter} & \mathrm{units} & \mathrm{total} \\
        \noalign{\smallskip}
        \hline
        \noalign{\smallskip}
        L_{\rm [C\,{\sc II}]} & \log_{10}\,({\rm L}_{\odot}) & 9.00 \\
        M_{\rm out} & \log_{10}\,({\rm M}_{\odot}) & 8.98 \\
        \noalign{\smallskip}
        v_{\rm out} & {\rm km~s^{-1}} & 577\pm 39 \\
        R_{\rm out} & {\rm arcsec} & 0.23 \\
        \dot{M}_{\rm out} & {\rm M}_{\odot}~{\rm yr^{-1}} & 375\pm 25 \\
        \dot{E}_{\rm out} & 10^{43}~{\rm erg~s^{-1}} & 3.93\pm 0.65 \\
        \dot{P}_{\rm out} & 10^{36}~{\rm dyn} & 1.36\pm 0.13 \\
        \dot{E}_{\rm out}/L_{\rm bol} & \% & 0.0029\pm 0.0005 \\
        \dot{P}_{\rm out}/(L_{\rm bol}/c) & & 0.0300\pm 0.0028 \\
        \noalign{\smallskip}
        \hline
    \end{array}
    $$
\end{table}

\begin{table*}
    \caption[]{Outflow energetics for Clump method}
    \label{tab:method2}
    $$
    \begin{array}{llllll}
        \hline
        \noalign{\smallskip}
        \mathrm{parameter} & \mathrm{units} & \mathrm{red-low} & \mathrm{red-high} & \mathrm{blue} & \mathrm{total} \\
        \noalign{\smallskip}
        \hline
        \noalign{\smallskip}
        L_{\rm [C\,{\sc II}]} & \log_{10}\,({\rm L}_{\odot}) & 8.65 & 7.32 & 8.72 & 9.00 \\
        M_{\rm out} & \log_{10}\,({\rm M}_{\odot}) & 8.64 & 7.31 & 8.70 & 8.98 \\
        \noalign{\smallskip}
        v_{\rm out} & {\rm km~s^{-1}} & 413\pm 63 & 748\pm 30 & 549\pm 11 & \\
        R_{\rm out} & {\rm arcsec} & 0.17 & 0.17 & 0.20 & \\
        \dot{M}_{\rm out} & {\rm M}_{\odot}~{\rm yr^{-1}} & 199\pm 22 & 14\pm 0.6 & 227\pm 4 & 440\pm 27 \\
        \dot{E}_{\rm out} & 10^{43}~{\rm erg~s^{-1}} & 1.53\pm 0.40 & 0.25\pm 0.02 & 2.37\pm 0.10 & 4.18\pm 0.56 \\
        \dot{P}_{\rm out} & 10^{36}~{\rm dyn} & 0.63\pm 0.10 & 0.06\pm 0.004 & 0.82\pm 0.02 & 1.52\pm 0.12 \\
        \dot{E}_{\rm out}/L_{\rm bol} & \% & & & & 0.003\pm 0.0004 \\
        \dot{P}_{\rm out}/(L_{\rm bol}/c) & & & & & 0.033\pm 0.0027 \\
        \noalign{\smallskip}
        \hline
    \end{array}
    $$
\end{table*}

\begin{table*}
\centering
    \caption[]{Outflow energetics for Resolved method}
    \label{tab:method3}
    $$
    \begin{array}{llllll}
        \hline
        \noalign{\smallskip}
        \mathrm{parameter} & \mathrm{units} & \mathrm{red-low} & \mathrm{red-high} & \mathrm{blue} & \mathrm{total} \\
        \noalign{\smallskip}
        \hline
        \noalign{\smallskip}
        v_{\rm out} & {\rm km~s^{-1}} & ^{a} & ^{a} & ^{a} & \\
        R_{\rm out} & {\rm arcsec} & \star & \star & \star & \\
        \dot{M}_{\rm out} & {\rm M}_{\odot}~{\rm yr^{-1}} & 552\pm 42 & 21\pm 1 & 365\pm 21 & 939\pm 64 \\
        \dot{E}_{\rm out} & 10^{43}~{\rm erg~s^{-1}} & 6.4\pm 1.2 & 0.3\pm 0.03 & 3.6\pm 0.5 & 10.3\pm 1.8 \\
        \dot{P}_{\rm out} & 10^{36}~{\rm dyn} & 2.1\pm 0.2 & 0.09\pm 0.004 & 1.3\pm 0.1 & 3.5\pm 0.3 \\
        \dot{E}_{\rm out}/L_{\rm bol} & \% & & & & 0.0074\pm 0.0009 \\
        \dot{P}_{\rm out}/(L_{\rm bol}/c) & & & & & 0.0757\pm 0.0054 \\
        \noalign{\smallskip}
        \hline
    \end{array}
    $$
    \centering
    \begin{minipage}{0.5\textwidth}
    $L_{\rm [C\,{\sc II}]}$ and $M_{\rm out}$ in this table are the same as those estimated by method 2 in Table \ref{tab:method2}.\\
    The velocity related for each pixel of each outflow component with $^{a}$ is calculated from the fitting at the relevant ring as shown in Paper I.\\
    The radius for each pixel related with $^{\star}$ is the distance relative to the geometric center of the integrated line flux.
    \end{minipage}
\end{table*}

\subsection{AGN nuclear outflows--ISM interaction}\label{impact}
\cite{2021A&A...654A..37D} and \cite{2024ApJ...964...95S} have shown that there may be substantial star-formation (SF) activity in the host galaxy of W2246-0526, which leads the question whether nuclear SF could be driving the observed outflows. The most direct estimate of SFR in an obscured system is the dust continuum emission. Unfortunately,
the nuclear SFR cannot be reliably estimated in W2246--0526, as \citet{2025A&A...695L..15F} recently found that the contribution of SF to the nuclear dust heating is only subdominant, with respect to the central quasar, only allowing us to place a very conservative upper limit. To obtain this limit, we first estimate the SFR following the method of \cite{2021A&A...654A..37D} and then use Equation (6) of \citet{2025ApJ...989..230V} to estimate the power it transmits into the ISM. Specifically, we scale the M82 starburst SED template to match the rest-frame 158 $\mu$m dust-continuum flux from our high-resolution observations, integrate the scaled template over 8--1000 $\mu$m to obtain $L_{\rm IR}$, and convert $L_{\rm IR}$ to SFR using the calibration $\mathrm{SFR}/L_{\rm IR}=1.48\times10^{10}~[\mathrm{M_\odot~yr^{-1}}]/[\mathrm{L_\odot}]$ from \cite{2011ApJ...737...67M} for a \cite{2001MNRAS.322..231K} IMF. The resulting upper limit on the SFR is 1380~$\pm~9$ $\rm M_{\odot}$ yr$^{-1}$, which implies an upper limit on its transmited power of $(4.0\pm0.03)\times10^{43}~\mathrm{erg~s^{-1}}$. This very conservative upper limit is only comparable to the low end of the estimated range for the nuclear kinetic power of the [C~{\sc ii}]-traced outflows ($4$--$10\times10^{43}~\mathrm{erg~s^{-1}}$; see Tables \ref{tab:method1}, \ref{tab:method2}, and \ref{tab:method3}). We thus conclude that the nuclear SFR is insufficient to sustain these outflows and they instead must be driven by the quasar.

While the [C~{\sc ii}] outflows in W2246--0526 offer a unique opportunity to study AGN feedback, the driving mechanism, whether jet or AGN accretion-disk wind, remains unclear. Both can interact with the ISM and produce outflows and radio emission (e.g., \citealt{2020MNRAS.491...92L,2024MNRAS.528.3696L}). In particular, AGN winds interact with the interstellar medium (ISM), generating shocks that accelerate electrons and produce synchrotron radio emission (e.g., \citealt{2024MNRAS.528.3696L, 2025MNRAS.537.2003F}). 
Below we argue that although jets cannot be completely ruled out, the wind-shock scenario is more plausible.
First, VLBI observations of W2246--0526 reveal a compact pc-scale radio core \citep{2020ApJ...905L..32F}, suggesting a lack of extended radio lobes. However, due to the limited resolution and the lack of a spectral index measurement, this core could equally be a stationary jet base or a parsec-scale radio-emitting outflow. Although kpc-scale extended radio lobes---comparable in extent to the nuclear [C~{\sc ii}] outflows detected here---could be resolved out in the VLBI observations, the low-resolution ($5.4''$) VLA/FIRST observations indicate a total 1.4 GHz radio power of only $2.1 \times 10^{41}~\mathrm{erg\,s^{-1}}$ for W2246--0526. This is about two orders of magnitude lower than the kinetic power of the [C~{\sc ii}] outflows ($3.5\mbox{--}10~\times10^{43}~\mathrm{erg\,s^{-1}}$), suggesting that the [C~{\sc ii}] outflows are unlikely to be jet-driven.
Second, 
based on a sample of 38 radio-selected broad-lined quasars with 1.0 $<$ z  $<$ 1.5, all with 25.5 W~$\rm Hz^{-1} <$ log$L_{\rm 1.4GHz} <$ 26.5 W~$\rm Hz^{-1}$, \cite{2025MNRAS.537.2003F} found that the dusty (E (B-V) $>$ 0.1 mag) quasars in that sample likely have excess radio emission linked to wind-driven outflows that shock the surrounding dusty medium. Taken together, these lines of evidence suggest that the [C~{\sc ii}] outflows in W2246--0526 are most likely driven by wide-angled, sub-relativistic quasar winds launched from the accretion disk, rather than by a radio jet.

Considering all this, we posit that wide-angled, sub-relativistic quasar winds
run into the ISM close to the nucleus of W2246--0526, launching cold AGN
outflows traced by [C~{\sc ii}]. These outflows interact with the dense, clumpy ISM in the nuclear region \citep{2024A&A...682A.166F}, which slows them down and potentially inhibits their development.
This results in asymmetric/trapped outflows observed in our high-resolution data, with low velocities of 400--800~km~s$^{-1}$ (median $590\pm40$~km~s$^{-1}$). This is supported by the fact
that these are much slower than other [C~{\sc ii}] outflows observed in the literature, such as the $\sim1010$~km~s$^{-1}$ outflow in the IR-bright QSO J1148+5251 \citep{2012MNRAS.425L..66M}.

Our outflow energetics (Tables~\ref{tab:method1}--\ref{tab:method3}) yield kinetic and momentum load factors of $\sim0.01\%$ and $\sim0.1$, respectively, qualitatively consistent with recent simulations of AGN-driven outflows in a more realistic, clumpy environment \citep{2024MNRAS.533.1733W}, where cold outflows carry only a small fraction of the total outflowing gas energy and momentum ($\dot{E}_{\rm out}/L_{\rm bol}\lesssim0.02\%$, $\dot{P}_{\rm out}/(L_{\rm bol}/c)\lesssim0.01$ for outflows moving at a few hundred $\rm ~km~s^{-1}$). 
Our measured [C~{\sc ii}] outflow kinematic loading factor is significantly lower than the fiducial efficient feedback efficiency (typically $\sim0.1\%$--$5\%$) adopted in theoretical simulations. However, a direct comparison between these two quantities is physically inappropriate since feedback efficiency in the simulations refers to the total energy injected into the ISM across all gas phases, not individual phases \citep{2018NatAs...2..198H}, whereas observations are typically able to access only a specific outflow component.
Furthermore, the majority of the kinetic energy may reside in a hot phase gas ($T$ $\sim10^7$--$10^8$ K) that is largely invisible to typical optical or radio observations \citep{2024MNRAS.533.1733W}. Fortunately, available JWST NIRspec and MIRI observations for W2246--0526 show  the nuclear outflows traced by hydrocarbon features (dusty outflows) and traced through H$\alpha$ (ionized outflows) are significantly more energetic, with kinematic load factors of 0.7\% and 0.2-10\%  \citep{2025ApJ...989..230V}, respectively, than those traced by [C~{\sc ii}]. Therefore, when considering these multi-phase outflows, their total kinematic energy in W2245-0526 is consistent with the fiducial efficient feedback efficiency adopted in theoretical simulations, indicating efficient AGN feedback.

We consider two aspects that highlight AGN feedback traced by [C{~\sc ii}] emission in W2246--0526. The first one is that the [C~{\sc ii}] outflows may be episodic. As discussed in Paper I, the energy injected by multiple [C~{\sc ii}] outflow episodes are expected in W2246--0526 to maintain the nuclear dispersion-dominated gas distribution, which would otherwise quickly collapse into a rotating disk (see similar cases in \citealt{2006AJ....131.1961V}). Thus, the cumulative feedback   of multiple episodes could be substantial over long timescales, even if instantaneous coupling efficiencies appear low. 
The second aspect is that the current [C{~\sc ii}] outflows we observed may be still critically affecting the host galaxy on long timescales, since it already shows some of the most powerful outflows known traced by [C{~\sc ii}]. However, the link between the strength of individual outflows and galaxy quenching is unclear, as the outflow kinetic powers have generally not been computed in the simulations \citep{2024MNRAS.533.1733W}. Moreover, theoretical simulations have not yet considered extremely luminous systems such as W2246--0526.

\subsection{Global feedback effect of AGN nuclear outflows on the host galaxy}\label{combine_deep_cii}

\begin{figure}[tbp!]
\centering
\includegraphics[width=1.\columnwidth]{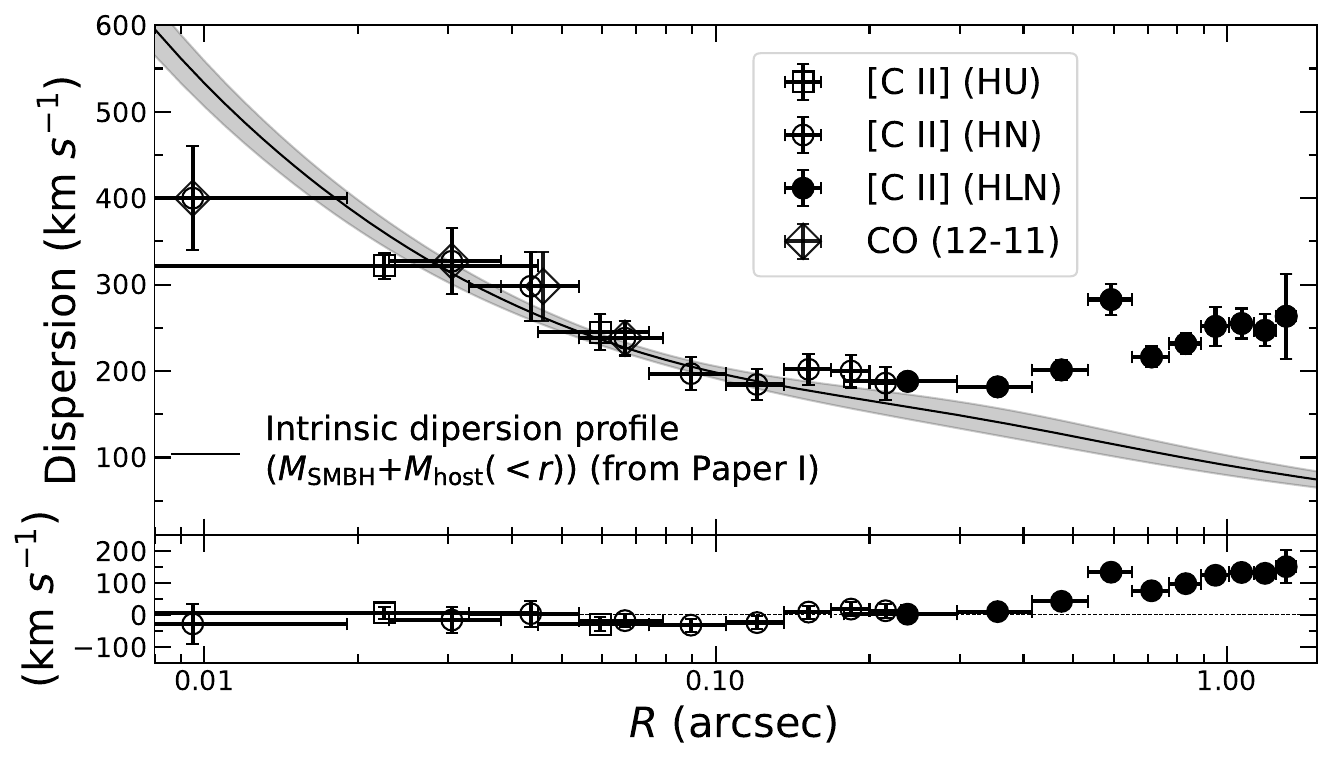}
\caption{Top: Outflow-free [C~{\sc ii}] host radial velocity dispersion profile from the nucleus to galaxy scales ($\sim$9\,kpc), with the measured CO (12--11) nuclear
data points from Paper~I overlaid. The black line shows the total intrinsic velocity dispersion of the best-fit SMBH and host-galaxy dynamical masses from Paper~I, and the grey regions mark the $1\sigma$ confidence intervals. Bottom: residuals between the best-fit dynamical model of Paper~I and the host radial
velocity dispersion profile with considering the beam smoothing effect. Radii are measured along the major axis, with each value corresponding to the distance of the midpoint of a ring from the center.}
\label{dispersion_profile}
\end{figure}

\begin{figure}[tbp!]
\centering
\includegraphics[width=1.0\columnwidth]
{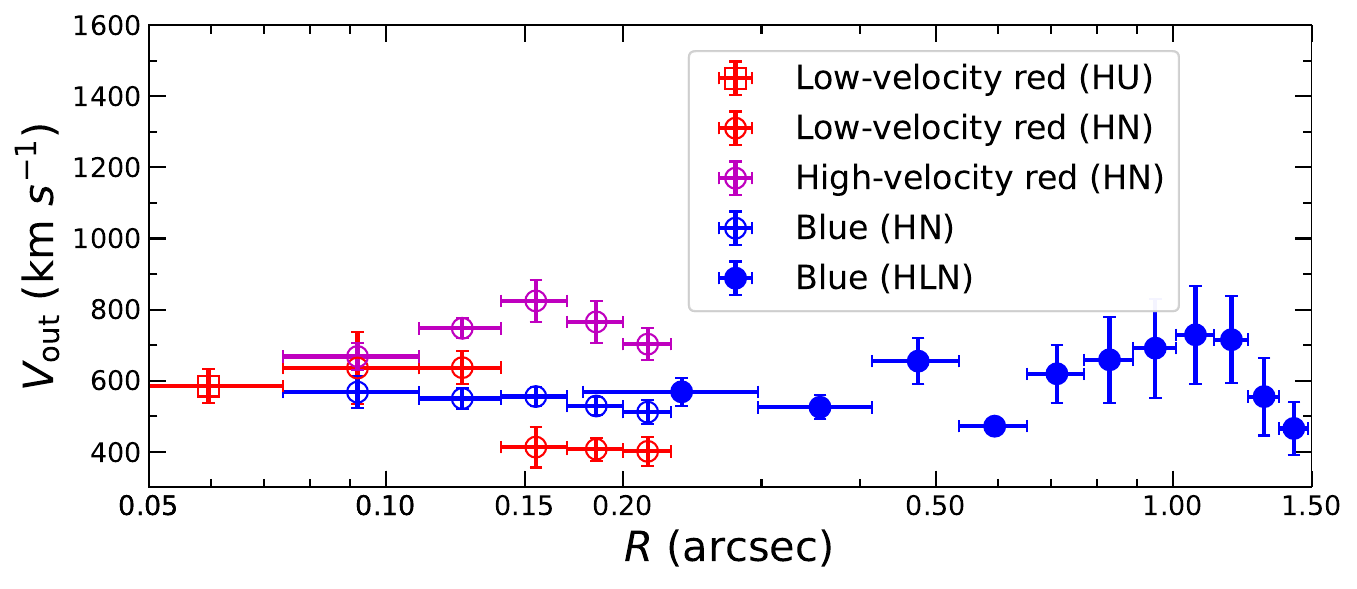}
\caption{Same as Figure \ref{dispersion_profile}, but for the radial profiles of outflow velocity $V_{\rm out}$. Since the red outflows are largely compact in the high-resolution data, we only show the $V_{\rm out}$ radial profile for the blue outflows in the combined data cube.}
\label{dispersion_profile_vout}
\end{figure}

\begin{figure}[htbp!]
\centering
\includegraphics[width=1
\columnwidth]{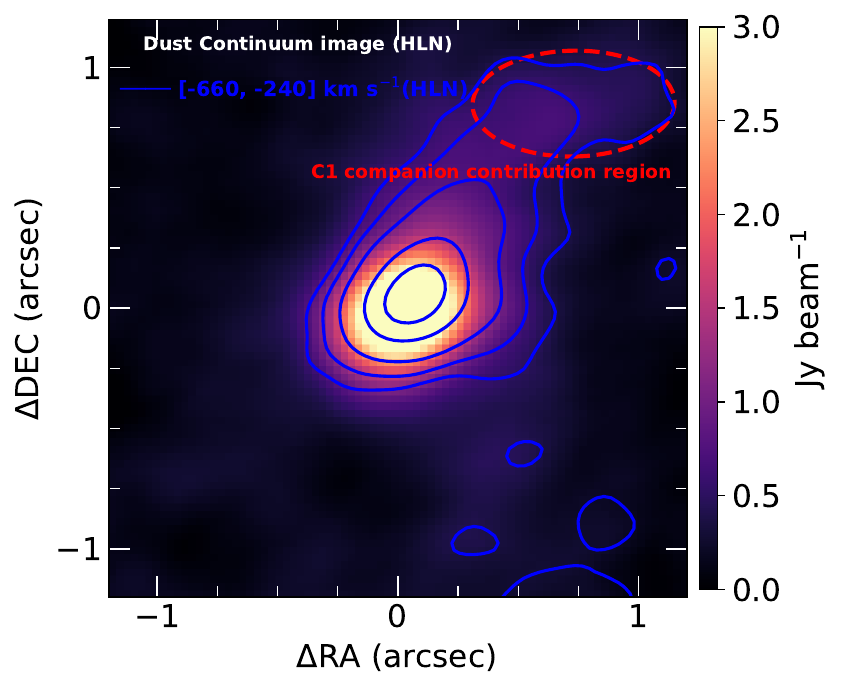}
	\caption{Same as Figure \ref{M1_outflows} but for, 
    displaying the blue-shifted gas collapsed from the high-velocity channels of [-660,-420] km$~\rm s^{-1}$ in the HLN, but overlaid on the dust continuum image near the [C~{\sc ii}] line mapped by the same cube. C1 companion contribution region indicated by the ring fitting for the [C~{\sc ii}] integrated spectra (see Figure \ref{combined_ring_fitting2}, and Table \ref{mc_fitting_table_combined} for the corresponding spatial scales), is shown as 
 the dashed red ellipse.
    }
\label{hires_deep_con_cii_overlaid}
\end{figure}

In this Section, we use the HLN to explore if the asymmetric nuclear outflows are really stuck in the nuclear region of W2246‑0526, or can extend further into the host galaxy.

The right panel of Figure~\ref{M1_outflows} shows the blue- (red-) shifted gas structures from HLN obtained in an analogous manner to those shown in the left panel of Figure~\ref{M1_outflows} for the HN alone. There, the blue-shifted gas are found to be very extended, reaching out to
a radius of $\sim$10 kpc, and overlapping with northwestern merging companion C1 found by \cite{2016ApJ...816L...6D} and \cite{2018Sci...362.1034D}, suggesting the blue outflows may extend as far as the C1 with a radius of $\sim$10 kpc. C1 is located at a projected distance of $\sim$ 7.5 kpc from the center of W2246--0526 (see below).
The red-shifted gas structures,
on the other hand, show no significant additional extension. The integrated flux of HLN red shifted gas structures is only higher, with a factor of 1.15, than that of HN after beam smoothing to match the beam size of HLN, suggesting the red outflows they are contained within the nuclear regions. Furthermore, these structures are consistent with the velocity gradients on the M1 map for the HLN as similar as the HN, suggesting the outflows may dominate the velocity field.

We apply the same ring-fitting procedure of HN to HLN, to obtain the host and blue outflows' properties on galaxy scales, in particular the radial host dispersion profile and $V_{\rm out}$. The details and results of the ring-fitting are summarized in Appendix~\ref{app:combined_ring_fits}.

The top panel of Figure~\ref{dispersion_profile} shows the host radial velocity dispersion profile obtained from the ring fitting method of Section~\ref{spectra_fitting}. It spans from the nuclear region (high-resolution
data; Figures S12, S13 and Table S3 of Paper~I) to the galaxy scale (combined data; Figures~\ref{combined_ring_fitting1} and~\ref{combined_ring_fitting2}, and Table~\ref{mc_fitting_table_combined}). Ring 11 of the combined data is excluded from both this profile and the later dynamical modeling because of its weak host emission (Figure~\ref{combined_ring_fitting2}), so the profile extends only to 1.37$^{\prime\prime}$ (9~kpc). The profile shows a central peak from the black hole potential, a flat plateau of $\sim$200~km~s$^{-1}$ out to 0.4$^{\prime\prime}$ (2.6~kpc), corresponding ring 2 from combined data, and then starts to rise up to $\sim$300~km~s$^{-1}$ at 1.37$^{\prime\prime}$ (9~kpc). As in Paper~I, the inner profile ($<0.23^{\prime\prime}$ (1.5~kpc)) is consistent with a central SMBH of $6.5_{-0.7}^{+0.6}\times10^{9}~\rm M_{\odot}$ plus a host of $M_{\rm Host}^{\rm Total} = 1.3^{+0.6}_{-0.5}\times10^{10}\,\mathrm{M}_{\odot}$ ($n=1.09_{-0.43}^{+0.58}$, $R_{\rm e}=1.36_{-0.17}^{+0.16}$ kpc). However, these two components cannot explain the high dispersion beyond 0.4$^{\prime\prime}$ (2.6~kpc) (see bottom panel of Figure~\ref{dispersion_profile}).

As in Paper~I, the total dynamical host mass from the inner profile is lower than the observed stellar mass of \(2\text{–}30\times10^{10}\,\mathrm{M}_{\odot}\) (JWST NIRSpec+MIRI; Paper~I; \citealt{2018Sci...362.1034D}), likely because the galaxy-scale host has a more diffuse stellar profile than the nuclear one. We therefore added a second S\'ersic host with fixed \(n=0.5\) (to minimize the mass contribution to the inner profile) to the Paper~I's preferred model to account for the high dispersion beyond 2.6~kpc. This yields \(M_{\mathrm{large\text{-}host}}=1.07^{+0.97}_{-0.88}\times10^{11}\,\mathrm{M}_{\odot}\)
but is a very poor fit (\(\chi^2_{\mathrm{d.o.f}}=6.4\)) that systematically underpredicts the outer dispersions, and requires an unphysical \(R_{\mathrm{e}}=17.45^{+15.39}_{-14.37}\)~kpc, larger than the entire merger system. If we restrict $R_{\rm e}$ to $\leq$ 5 kpc, we find that the second host component does not provide a statistically significant improvement in the $\rm \chi^{\rm 2}$ statistic. In this modeling, we only incorporate the dispersion data points of the HLN up to ring~6, since beyond this ring C1 contributes significantly to the ring integrated emission (see Figure~\ref{combined_ring_fitting2}), implying C1--host gravity interactions may perturb the host gas such that further kinematic complexity is responsible for the host high dispersion values. We also mask the ring~4 data point ($\sim$ 300~km~s$^{-1}$), likely affected by local kinematic complexity. Therefore, the rise in host dispersion profile from ring 3 of the HLN cannot be explained by gravity alone, implying strong interactions between the blue outflows and the galaxy-scale gas. Specifically, rings 4--6 are likely perturbed mainly by the blue-shifted outflows, while the outer rings are likely also affected by C1--host interactions. Note, beyond the ring 6 of HLN, the widths of the host and blue outflow components and their uncertainties become broader and bigger than those of inner rings (see Table \ref{mc_fitting_table_combined}), suggesting there the gas kinematics is very complex due to C1--host tidal interactions. Moreover, these two components are blended in the rings 10--11. This indicates that we cannot clearly separate the dynamical contribution of the merger from the blue outflows at present.

The $V_{\rm out}$ radial profile shows no significant trend in either the high-resolution alone or the combined data (see  Figure~\ref{dispersion_profile_vout}). Since the red outflows are compact, we only show the $V_{\rm out}$ radial profile for the blue outflows in the combined data cube (assuming the best-fit blue-shifted component from all the ring fitting of HLN are dominated by the blue outflows). For the blue outflows, $V_{\rm out}$ remains roughly constant at $\sim$600~km~s$^{-1}$ from the nuclear region out to the host-galaxy scale, suggesting little deceleration on large scales.

Figure \ref{hires_deep_con_cii_overlaid} shows the dust continuum with overlaid contours of the blue-shifted gas within [-660,-420] from the HLN.
The host morphology, as traced by the dust, is distinctly asymmetric. The southeast (about 0.6$^{\prime\prime}$ (3.9 kpc) in radius) is round and compact, while the northwest (1.48$^{\prime\prime}$ (9.6 kpc) in radius) extends as far
as the northwestern merging companion C1, which is indicated by the [C~{\sc ii}]
ring fitting (see Figure \ref{combined_ring_fitting2} and Table \ref{mc_fitting_table_combined} for the corresponding spatial scales). This northwest extension is likely driven by tidal interactions with C1, whereas the southeast, lacking nearby companions, is primarily shaped by the compact stellar distribution observed with HST and JWST (\citealt{2018Sci...362.1034D}; Paper I). Moreover, the spatial distributions of that elongated blue-shifted gas are consistent with this host-scale morphology traced by the dust. We speculate that the tidal interactions with C1 may be responsible for lowering the ISM density in that direction and allowing the nuclear blue outflows to reach larger scales than its red counterpart.

Taken together, our
results imply that these outflows' morphology and extent are largely determined by the asymmetries of the host galaxy ISM which is shaped by the gravitational interactions.

\section{Summary}
In this work, we have performed a detailed analysis of the [C{~\sc ii}] outflows within the central $\sim 1.5$ kpc of the most luminous dust-obscured quasar known, W2246--0526. We report on high-resolution ALMA observations obtained with a beam-size of 0.1$\arcsec$ (0.069$\arcsec$) in the natural- (uniform-) weighted cube. Modeling the spectrum of every pixel to isolate  emission from the outflows shows that they are asymmetric with relatively low velocities (400 $\rm km~s^{-1}$ $\le$ $v_{\rm out}$ $\le$ 800 $\rm km~s^{-1}$), suggesting these outflows are interacting with a very dense and inhomogeneous ISM that is slowing them down. The nuclear blue-shifted outflow is found along the direction towards the northwestern merging companion galaxy C1.
Despite their low velocities, W2246--0526 has some of the most powerful outflows known to date. 

Comparing gas kinematics between the high-resolution and moderate-resolution [C{~\sc ii}] data shows that the velocity gradient of the latter is mainly due to outflows rather than rotation.

We combine the high-resolution and low-resolution (but deep) [C{~\sc ii}] data, to overcome the MRS limit (0.52$\arcsec$) of the high-resolution observations to detect the extended [C{~\sc ii}] outflows. We find the blue-shifted gas extends as far as the companion galaxy C1, while the red-shifted gas remain trapped near the nucleus. However, due to the kinematic complexity, we cannot clearly separate the dynamical contribution of the merger from the extended blue outflows at present. Based on the simple ring spectral fitting,
the host ISM along these extended blue-shifted gas shows high dispersion, which cannot be accounted for by gravity-dominated dynamical models alone, implying the galaxy scale gas is likely perturbed by the blue outflows. Furthermore, these host high dispersion values are likely also related with C1-QSO-host gravity interactions on large galaxy scale when C1 has a significant contribution to the gas kinematics.
The host morphology traced by the dust continuum extends as far as C1, and is consistent with that of that blue-shifted gas. Therefore, the tidal interactions with C1 is likely responsible for lowering the ISM density in that direction and allowing the nuclear blue outflows to reach larger scales than its red counterpart.

\begin{acknowledgements}
    This work was supported by the grants from the Rubin-Chile Fund (DIA3324), the National Natural Science Foundation of
China (Nos.12588202, 11988101, 11973051, 1204130), and the International Partnership Program of Chinese Academy of Sciences, Program No.114A11KYSB20210010. Part of this research was carried out at the Jet Propulsion Laboratory, California Institute of Technology, under a contract with the National Aeronautics and Space Administration (80NM0018D0004). R.J.A and M.L is supported by FONDECYT grant number 1231718. R.J.A, M.L, MA, and J.G.L. acknowledge support from the ANID BASAL project FB210003. JGL and MA are supported by FONDECYT grant number 1252054 and gratefully acknowledge support from ANID MILENIO NCN2024\_112. 
RFA is supported by the European Research Council (ERC) under the European Union’s Horizon 2020 research and innovation programme (DistantDust, Grant agreement No. 101117541). M. S. was funded by Becas-ANID scholarship \#21221511.\\
\\
ALMA is a partnership of ESO (representing its
member states), NSF (USA) and NINS (Japan), together with NRC (Canada) and NSC and ASIAA (Taiwan), in cooperation with the Republic of Chile. The Joint ALMA Observatory is operated by ESO, AUI/NRAO and NAOJ.
\end{acknowledgements}

\bibliographystyle{aa}
\bibliography{sample631.bib}

\clearpage
\appendix
\counterwithin{table}{section}
\setcounter{table}{0}

\section{Ring fitting of the combined [C~{\sc ii}] data cube}
\label{app:combined_ring_fits}

This Appendix describes the integrated spectral ring-fitting used to derive the host and outflow properties on galaxy scales from HLN (see details for this cube in Table~\ref{data cube}). The fitting (see Section~\ref{combine_deep_cii} for details) follows the same ring-fitting procedure and priors adopted for the high-resolution data in Section~\ref{spectra_fitting}. 
Similar to the analysis of the high-resolution cube, we considered a central ellipse equal to the beam of the combined data cube (0.356$^{\prime\prime} \times$ 0.286$^{\prime\prime}$, PA of -66 deg), and 11 concentric elliptical rings ($C_{\rm R1}$--$C_{\rm R11}$) with a width 1/3 the size of the beam in each axis. This covers the scales over which the blue outflows exist. $C_{\rm R11}$, i.e.,
the outermost ring of the combined data cube, has major and minor axes of 1.48$^{\prime\prime}$ and 1.19$^{\prime\prime}$,
respectively. 
Figures~\ref{combined_ring_fitting1} and \ref{combined_ring_fitting2} show the ring spectral fits with Gaussian functions for the host dispersion and outflows, using the same priors as in the high-resolution analysis. Since the red outflows are compact in the nuclear region, we additionally limit the Gaussian widths of the two red outflow components within 250 and 190 km~$\rm s^{-1}$ based on their fitting results from high-resolution data alone (see Table S3 in Paper I).
We also include an extra Gaussian component (centered at $150~\mathrm{km\,s^{-1}}$ with width $100~\mathrm{km\,s^{-1}}$) to account for contamination from the C1 companion located northwest of W2246--0526 from $C_{\rm R6}$--$C_{\rm R11}$, with parameters pre-determined from inspection of the companion region. The best-fit parameters are listed in Table~\ref{mc_fitting_table_combined}.
Figure~\ref{combined_ring_fitting1} shows the integrated spectra and best-fit models for the central beam and the inner rings $C_{\rm R1}$--$C_{\rm R5}$, where no C1 companion contribution is included. In contrast, for the outer rings $C_{\rm R6}$--$C_{\rm R11}$ shown in Figure~\ref{combined_ring_fitting2}, an additional Gaussian component is required to account for contributions from the C1 companion.

\subsection{Best-fit spectral parameters}
\label{app:fit_parameters}

Table~\ref{mc_fitting_table_combined} lists the best-fit spectral parameters for each elliptical ring of the HLN, including host velocity dispersion, blue-shifted outflow centroid, red-shifted and blue-shifted velocity dispersions, and reduced $\chi^2$. For the two redshifted outflow components, the Gaussian widths are limited to $250$ and $190~\mathrm{km~s^{-1}}$, based on the high-resolution fits presented in Paper~I. Ring~11 is included in the table but excluded from the radial dispersion profile and dynamical modeling because of its weak host emission (see details in Section~\ref{combine_deep_cii}).

\begin{sidewaystable}[htbp!]
\caption[]{Best-fit spectral parameters for each elliptical ring of [C\,{\sc ii}] from the HLN (see Table \ref{data cube}). The outer radius is along the major-axis for each ring. CB stands for central beam. Numbers in parentheses indicate the uncertainties.}
\label{mc_fitting_table_combined}
$$
\begin{array}{cccccccc}
\hline
\noalign{\smallskip}
\mathrm{Rings} & r_{\rm out} & \sigma_{\rm host} & V_{\rm blue} & \sigma_{\rm red1} & \sigma_{\rm red2} & \sigma_{\rm blue} & \chi^{2}_{\rm d.o.f.} \\
\noalign{\smallskip}
& (\mathrm{^{\prime\prime}}) &  (\mathrm{km\,s^{-1}})  & (\mathrm{km\,s^{-1}}) & (\mathrm{km\,s^{-1}})&  (\mathrm{km\,s^{-1}}) &  (\mathrm{km\,s^{-1}})& \\
\hline
\noalign{\smallskip}
0\ (\mathrm{CB}) & 0.178 & 196.4\ (4.1) & -331.3\ (18.5) & 180.0\ (49.6) & -- & 215.4\ (10.4) & 1.6 \\
1 & 0.297 & 188.1\ (6.1) & -306.6\ (34.0) & 178.8\ (67.8) & -- & 222.6\ (15.8) & 1.0 \\
2 & 0.415 & 181.7\ (9.5) & -224.5\ (29.4) & 175.3\ (56.8) & -- & 255.4\ (14.0) & 0.7 \\
3 & 0.534 & 201.3\ (11.9) & -358.4\ (56.6) & 162.9\ (60.1) & 153.6\ (60.1) & 251.9\ (27.1) & 1.0 \\
4 & 0.653 & 282.7\ (18.3) & -200.1\ (50.0) & -- & -- & 230.9\ (11.1) & 1.1 \\
5 & 0.771 & 216.3\ (12.1) & -371.5\ (65.6) & -- & -- & 210.6\ (41.4) & 0.7 \\
6 & 0.890 & 231.8\ (11.8) & -438.2\ (92.8) & -- & -- & 187.3\ (65.5) & 0.8 \\
7 & 1.009 & 251.7\ (22.6) & -423.0\ (107.3) & -- & -- & 228.1\ (76.0) & 0.9 \\
8 & 1.127 & 255.0\ (18.2) & -404.9\ (102.1) & -- & -- & 275.3\ (78.9) & 0.8 \\
9 & 1.246 & 247.1\ (18.5) & -365.9\ (93.1) & -- & -- & 296.7\ (68.0) & 1.0 \\
10 & 1.365 & 263.4\ (49.4) & -200.1\ (91.4) & -- & -- & 301.6\ (51.6) & 2.1 \\
11 & 1.483 & 500.0\ (151.4) & -200.1\ (53.8) & -- & -- & 225.5\ (45.6) & 1.5 \\
\noalign{\smallskip}
\hline
\end{array}
$$
\end{sidewaystable}

\setcounter{figure}{0} 
\renewcommand{\thefigure}{A.\arabic{figure}}

\begin{figure*}[htb!]
\centering
\includegraphics[width=0.38\textwidth]{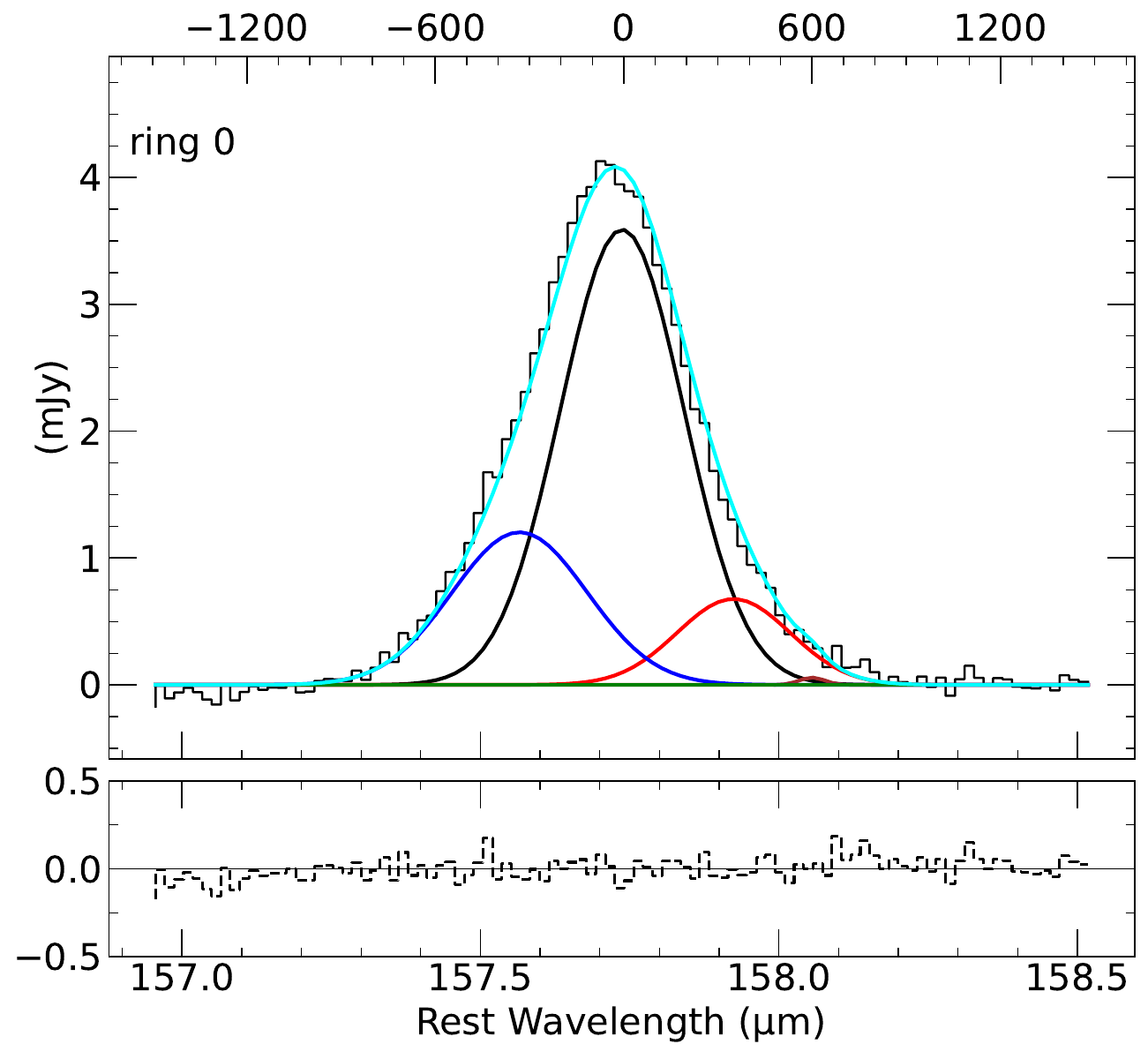}
\includegraphics[width=0.38\textwidth]{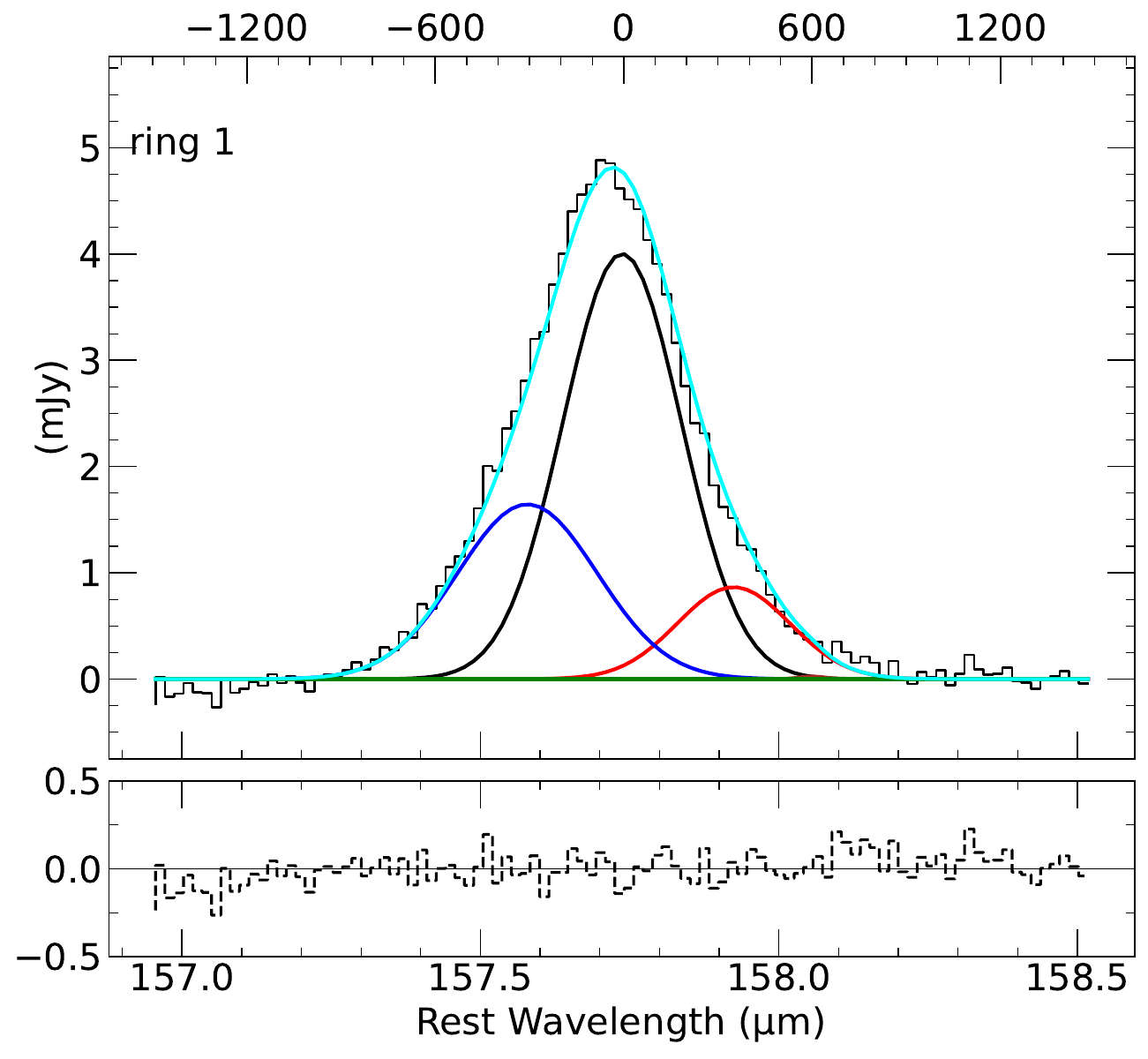}\\
\includegraphics[width=0.38\textwidth]{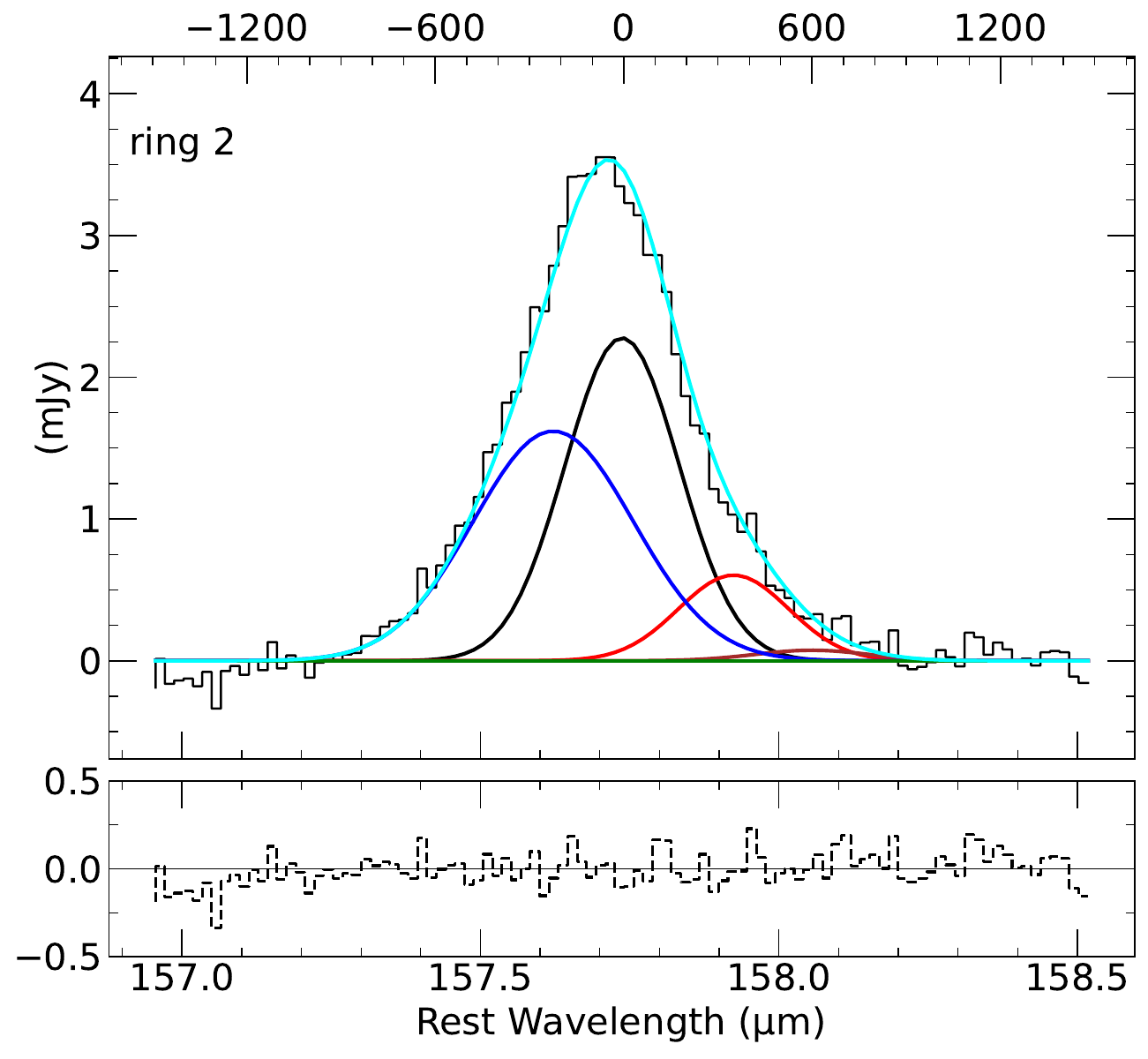}
\includegraphics[width=0.38\textwidth]{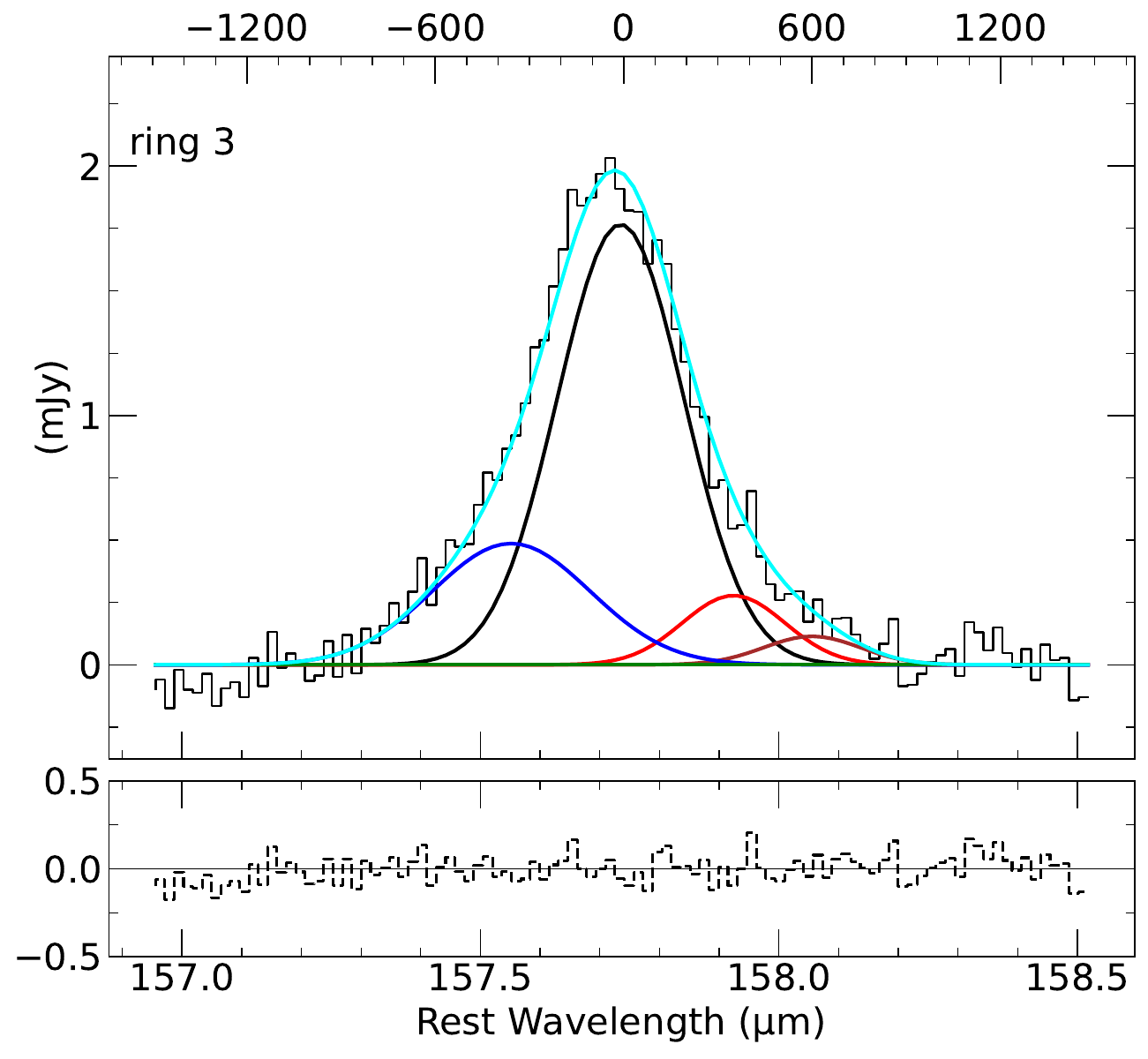}\\
\includegraphics[width=0.36\textwidth]{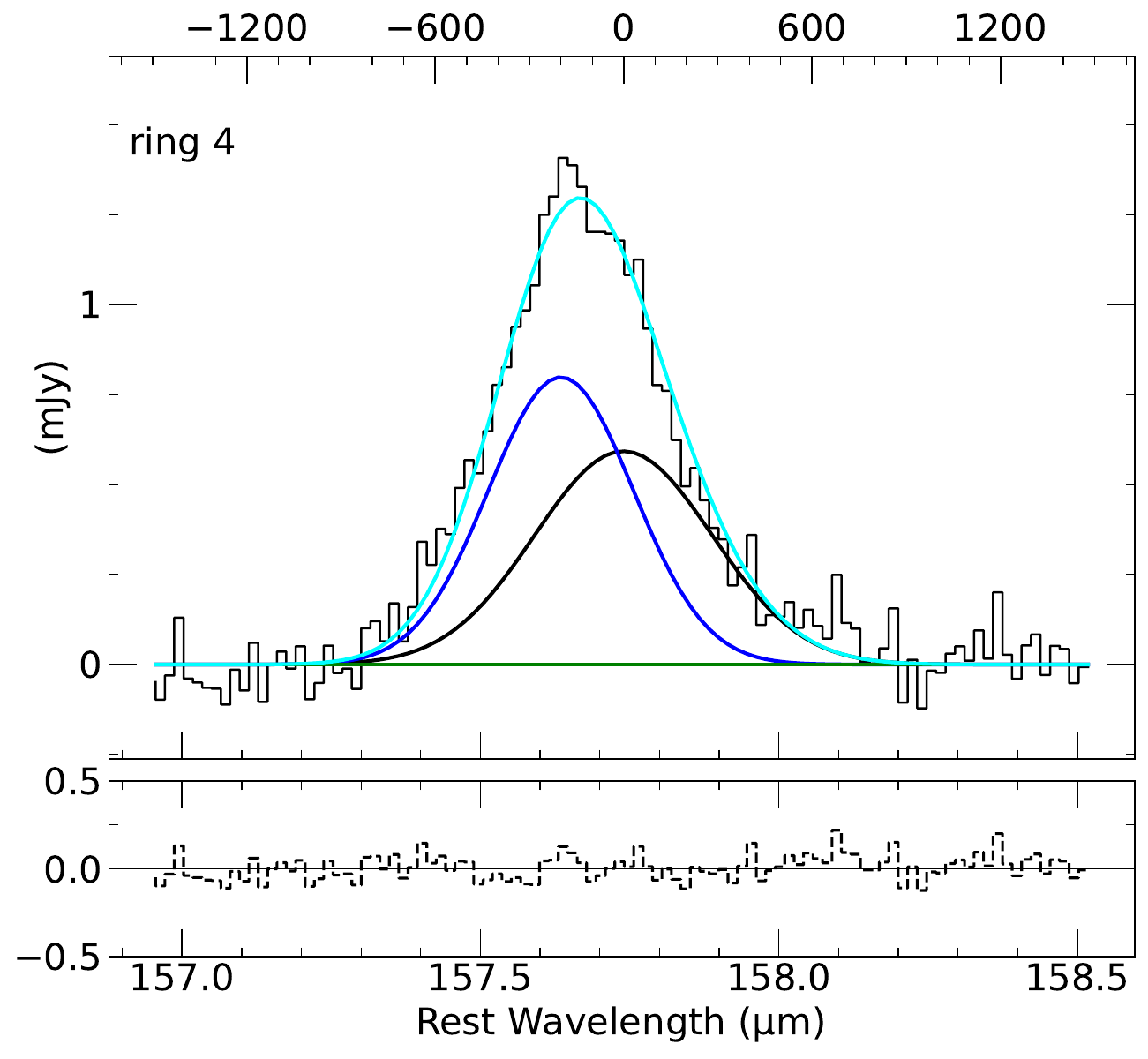}
\includegraphics[width=0.36\textwidth]{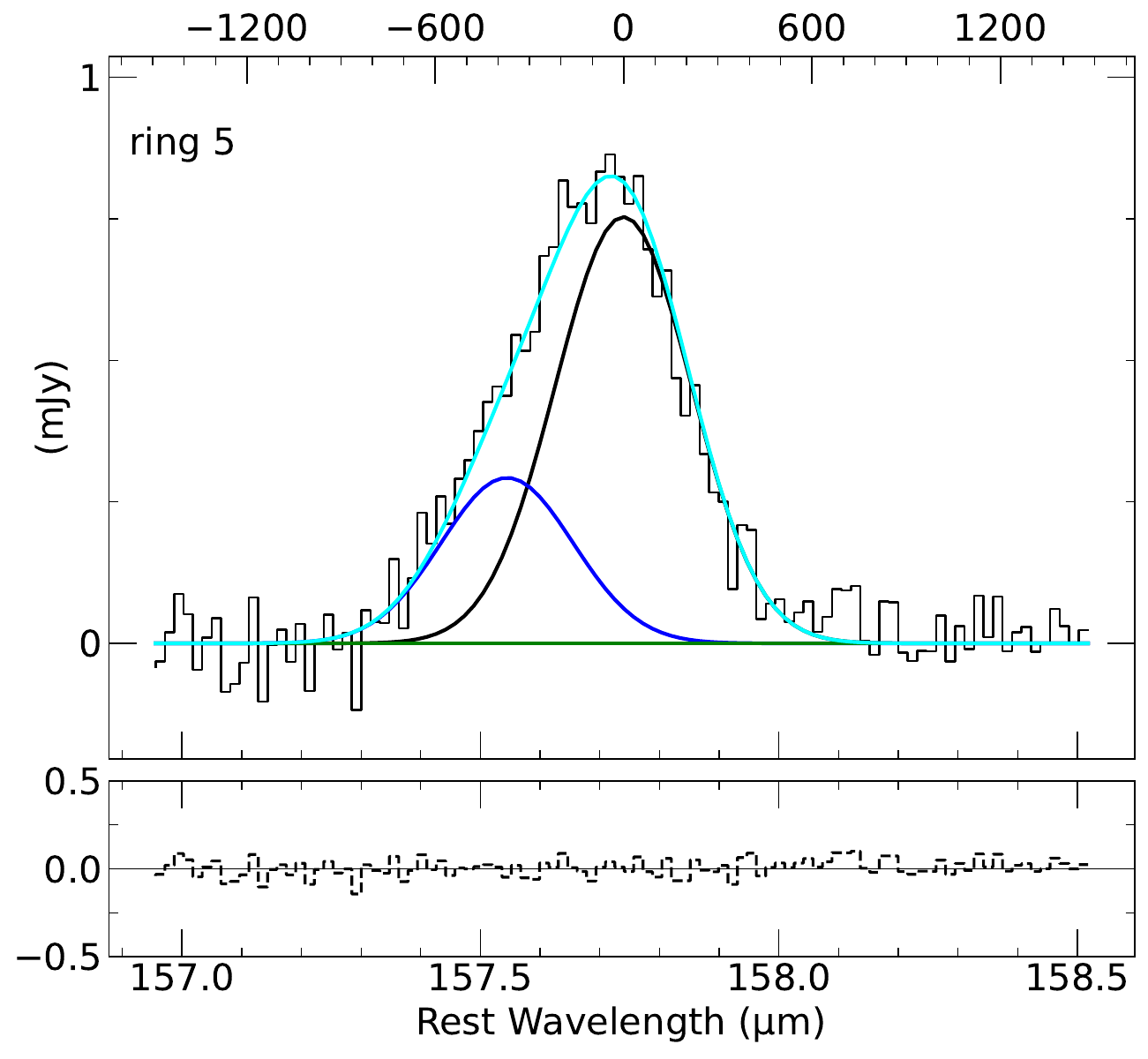}
 \caption{The integrated spectral fitting of the central beam and rings $C_{\rm R1}$--$C_{\rm R5}$ for the HLN (see Table \ref{data cube}). The grey, black, red/brown, and blue solid lines are the observed data, fitted host emission, low-/high-velocity red-outflows, and blue-outflows, respectively. The cyan solid lines sum the four total components.}
\label{combined_ring_fitting1}
\end{figure*}

\begin{figure*}[htb!]
\centering

\includegraphics[width=0.4\textwidth]{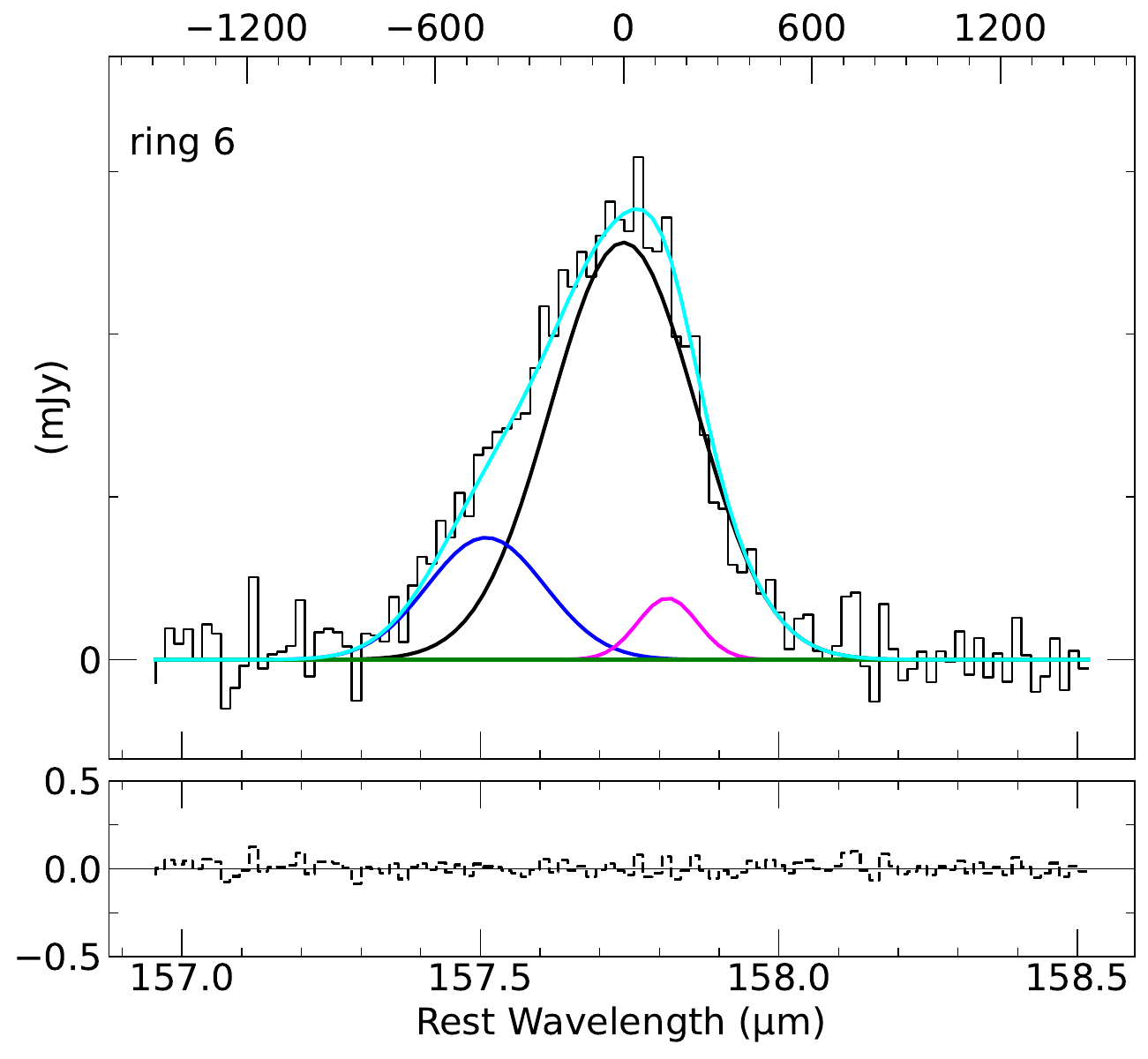}
\includegraphics[width=0.4\textwidth]{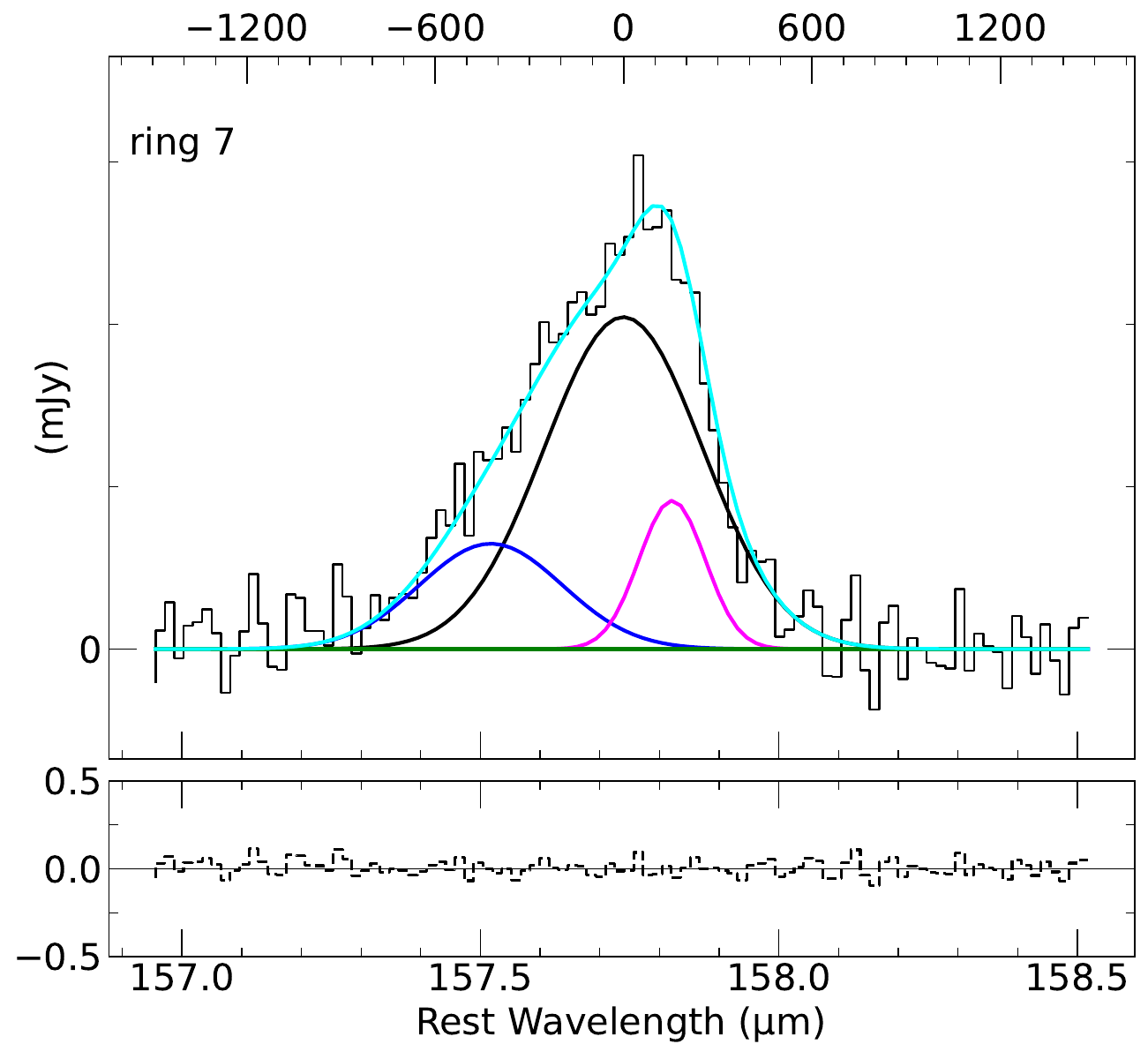}
\includegraphics[width=0.4\textwidth]{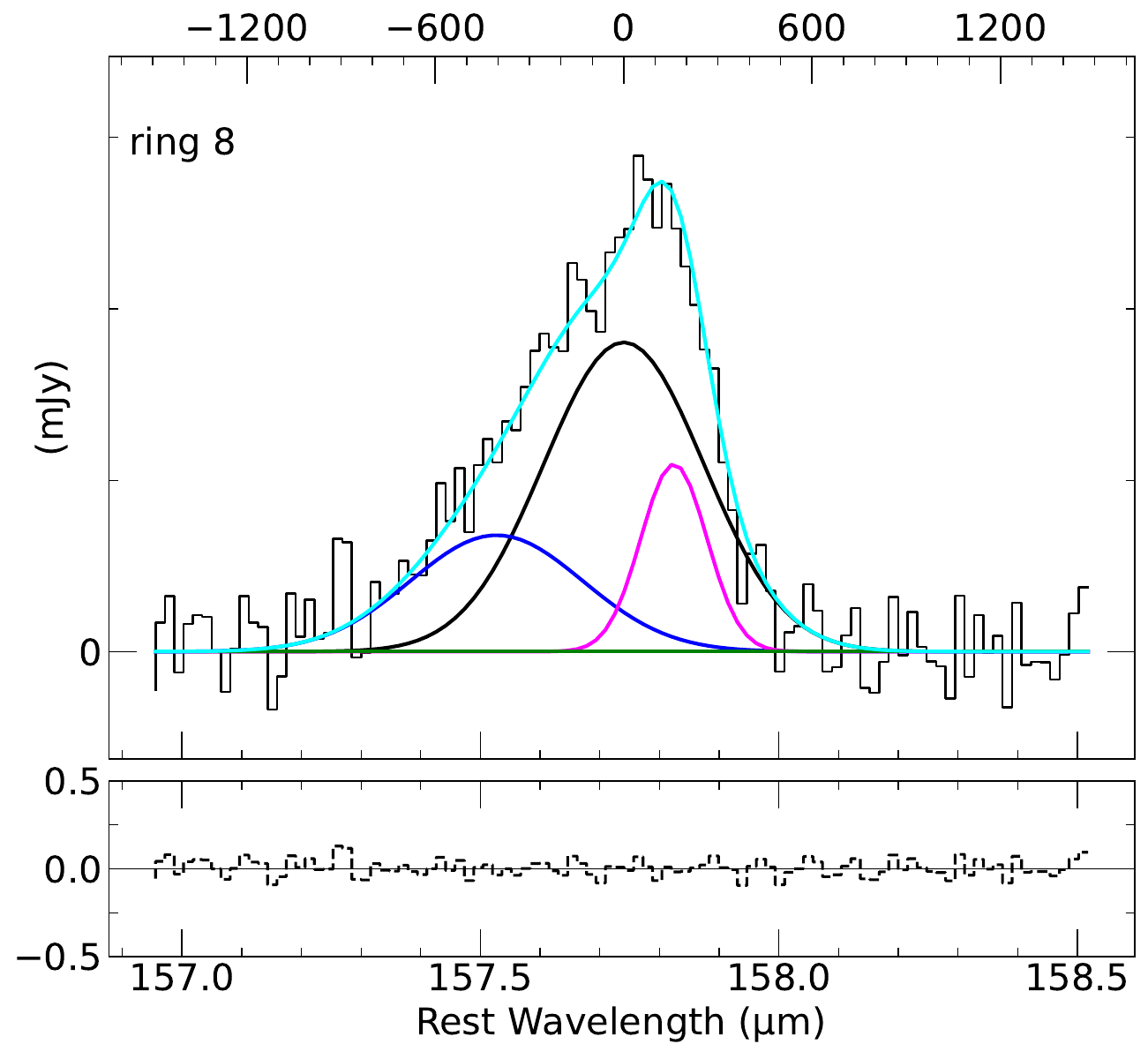}
\includegraphics[width=0.4\textwidth]{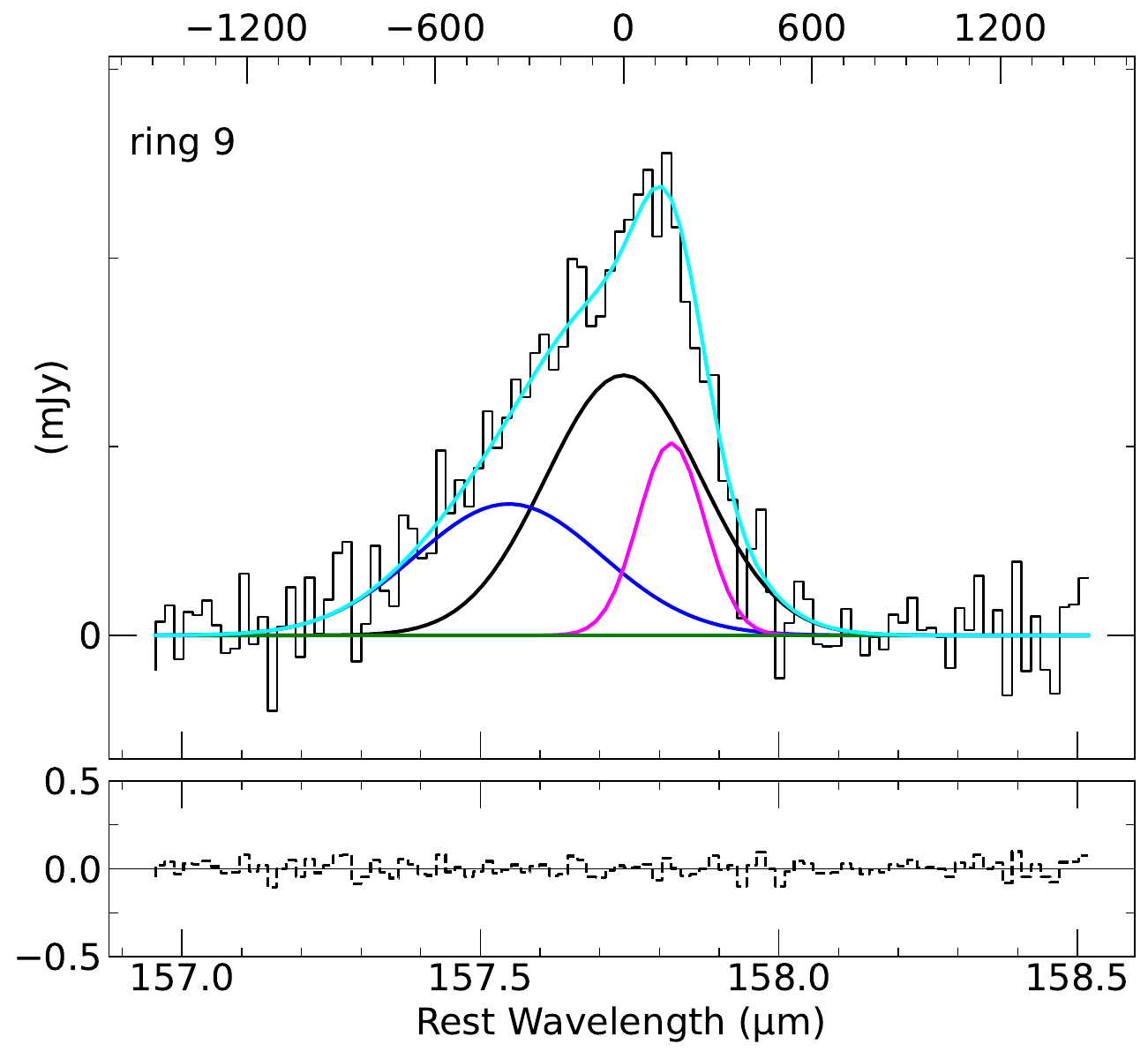}
\includegraphics[width=0.4\textwidth]{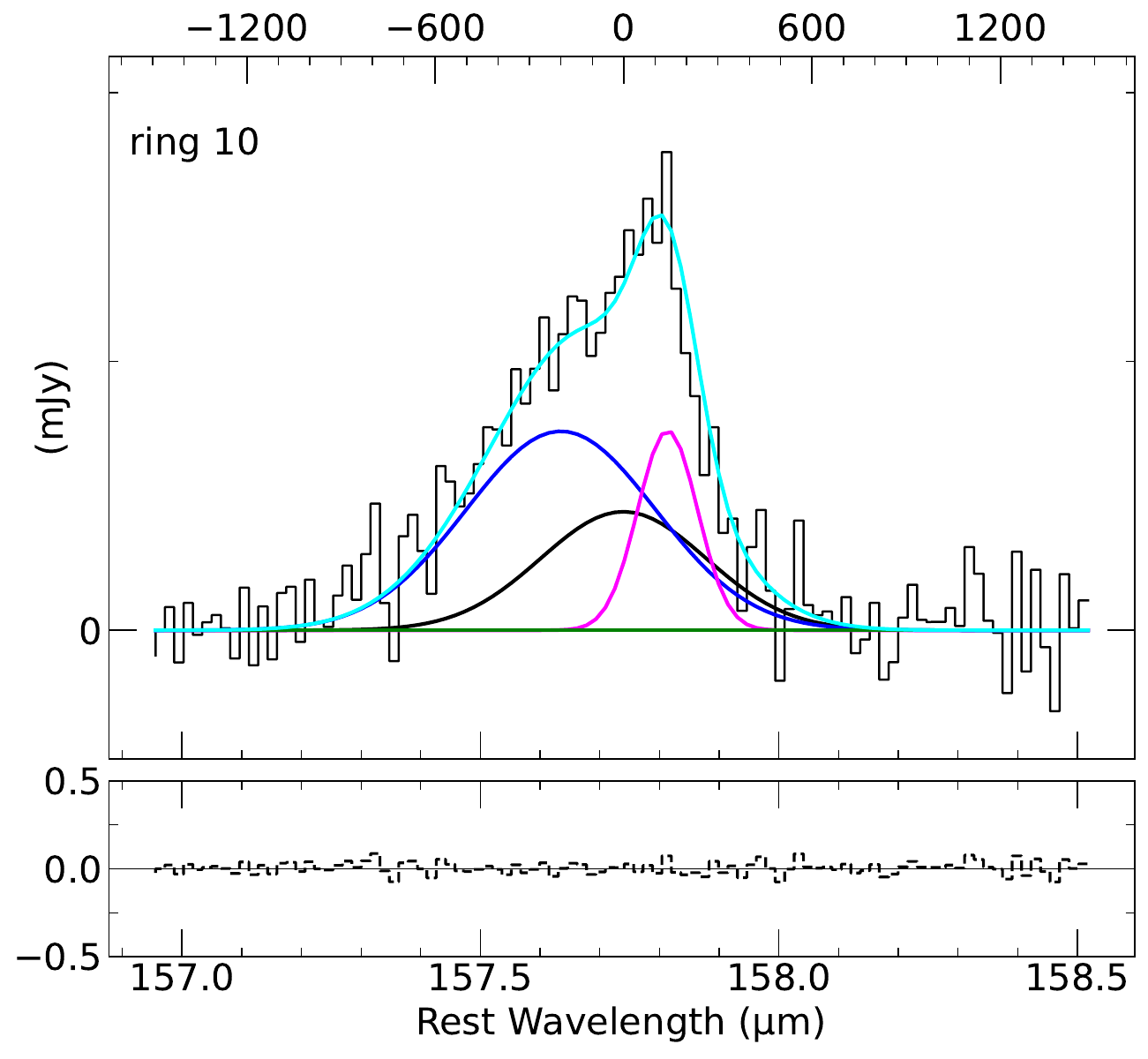}
\includegraphics[width=0.4\textwidth]{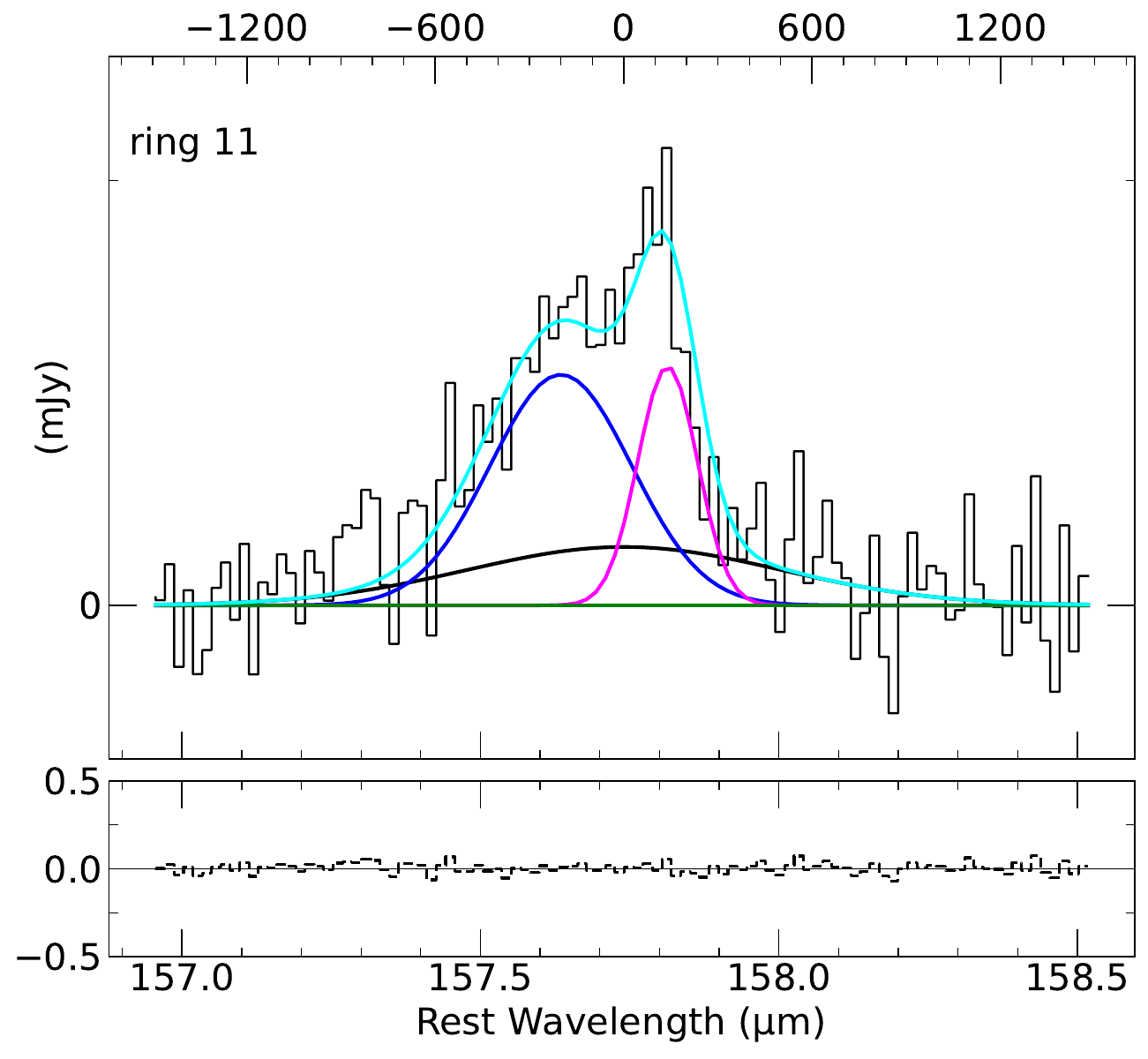}
 \caption{
 Similar to Figure \ref{combined_ring_fitting1}, but for spectral fitting of rings $C_{\rm R6}$--$C_{\rm R11}$ for the HLN (see Table \ref{data cube}). The grey, black, red/brown, and blue solid lines are the observed data, fitted host emission, low-/high-velocity red-outflows, and blue-outflows, respectively. The magenta solid lines are for the contributions from the C1 companion. The cyan solid lines sum the five total components.}
\label{combined_ring_fitting2}
\end{figure*} 

\end{document}